\documentclass[aps,prx,reprint,amsmath,amssymb,longbibliography]{revtex4-2}
\usepackage{bm}
\usepackage{graphicx,tikz}
\usetikzlibrary{arrows.meta,decorations.markings,decorations.pathmorphing}

\usepackage[colorlinks=true,linkcolor=blue,citecolor=blue,urlcolor=blue]{hyperref}
\usepackage{orcidlink}

\definecolor{draftblue}{rgb}{.3,.3,1}
\definecolor{revisionred}{rgb}{.8,0,0}

\newcommand{\vex}[1]{\bm{\mathrm{#1}}}
\newcommand{\EF}{E_F}
\newcounter{endmatterappendix}
\renewcommand{\theendmatterappendix}{\Alph{endmatterappendix}}
\newcommand{\EMappendix}[1]{%
  \par\refstepcounter{endmatterappendix}%
  \setcounter{equation}{0}%
  \renewcommand{\theequation}{\theendmatterappendix\arabic{equation}}%
  \renewcommand{\theHequation}{endmatter.\theendmatterappendix.\arabic{equation}}%
  \noindent\textit{Appendix \theendmatterappendix: #1.---}%
}

\begin{document}

\title{Pairing from dynamical screening in a single-flavor metal with Berry curvature}
\author{Yang-Zhi~Chou\,\orcidlink{0000-0001-7955-0918}}
\email{yzchou@umd.edu}
\author{Sankar Das~Sarma}
\affiliation{Condensed Matter Theory Center and Joint Quantum Institute,
  Department of Physics, University of Maryland, College Park, Maryland 20742, USA}
\date{\today}

\hypersetup{linkcolor=black,citecolor=black,urlcolor=black}
\begin{abstract}
We study pairing from dynamical Coulomb screening in a two-dimensional single-flavor metal with tunable Berry curvature and show that static-screening predictions may become invalid. In addition to the $L=-1$ pairing predicted by static screening for positive Berry curvature, other angular momentum channels (e.g., $L=1,3,5$) can support pairing depending on the frequency cutoff and interaction parameters. Dynamical screening generically produces a gap function that changes sign in frequency due to the competition between retarded attraction and instantaneous repulsion. Our results reveal that the dynamical effect of Coulomb screening cannot be ignored in single-flavor superconductivity with several competing pairing channels. We discuss the implications for quarter-metal superconductivity in rhombohedral multilayer graphene experiments.
\end{abstract}

\maketitle

\textit{Introduction.---} Recent rhombohedral graphene experiments \cite{HanT2025a,KalantreSS2026a,HuaZ2026,ZhengC2026} have uncovered quarter-metal superconductivity (SC) emerging from a spin- and valley-polarized normal state, suggesting a promising platform for the long-sought chiral superconductivity \cite{AliceaJ2012,KallinC2016}. Coulomb-driven pairing mechanisms, such as the Kohn-Luttinger mechanism \cite{KohnW1965}, have been discussed as potential explanations for the underlying SC \cite{ChouYZ2025,GeierM2025a,YangH2025a,Parra-MartinezG2025b,QinQ2026,May-MannJ2026a,JahinA2026,ShavitG2025,DongZ2026,ChenY2025a,PrimeauL2026,ZhaoJY2026a}. In particular, static screening favors a pairing state with negative chirality ($L=-1$ in most cases) in a normal state carrying positive Berry curvature \cite{GeierM2025a,YangH2025a,May-MannJ2026a,JahinA2026,GallegosCA2026} over a broad range of parameters (e.g., by tuning the quantum geometry). This interesting theoretical finding has been regarded as an important signature of repulsion-induced SC in a band with nontrivial quantum geometry \cite{May-MannJ2026a,TavakolO2026,GallegosCA2026}. If true, this is a conceptual paradigm for unconventional superconductivity.

\begin{figure}[t]
	\centering
	\includegraphics[width=0.48\textwidth,keepaspectratio]
	{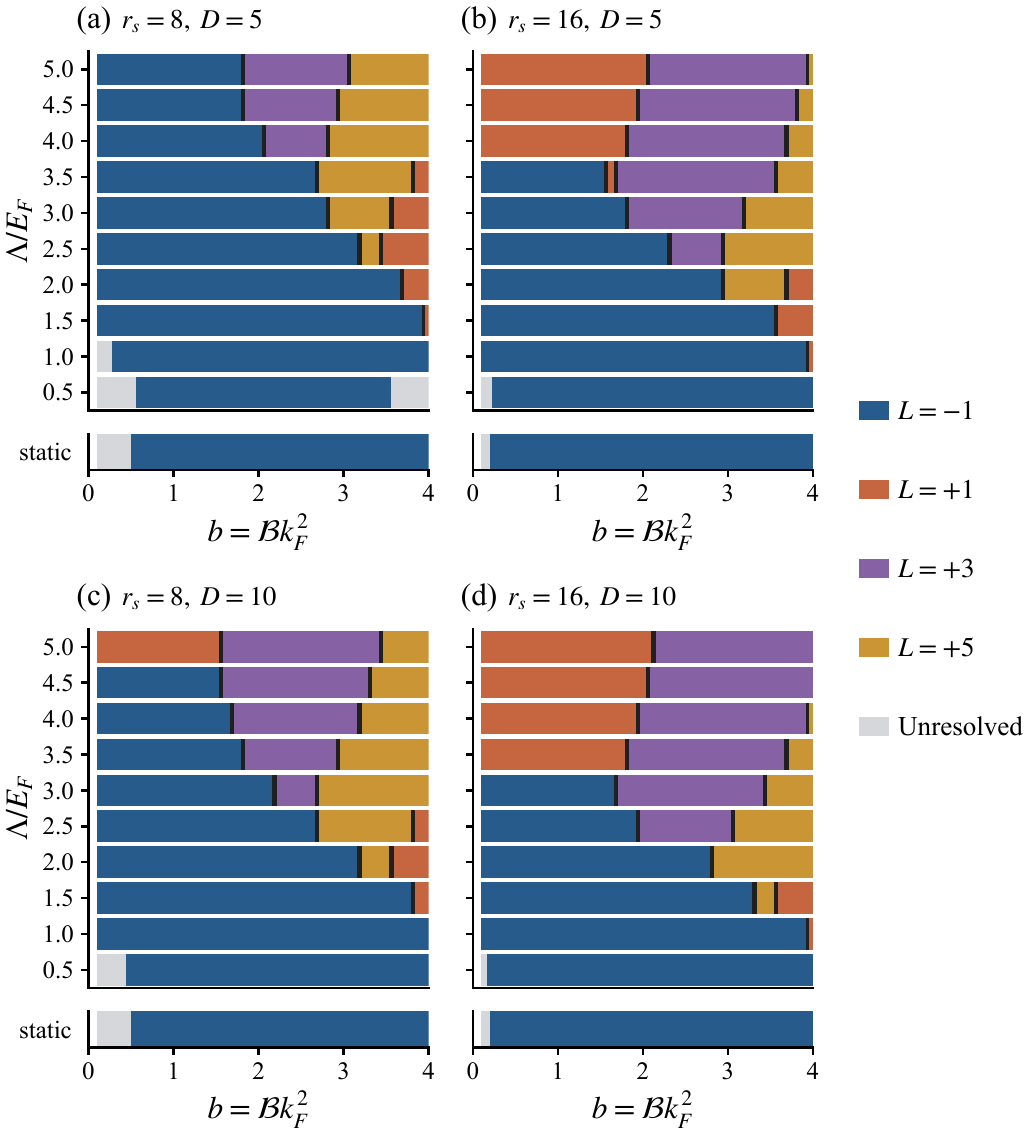}
	\caption{Phase diagrams as functions of $b=\mathcal B k_F^2$
		and the frequency cutoff $\Lambda/\EF$. The rows correspond to $D=5,10$, and the
		columns correspond to $r_s=8,16$. The leading instabilities are determined by solving Eqs.~\eqref{Eq:normal-Z} and \eqref{Eq:gap} with $\Lambda'=\EF$ and $T=0$ RPA screening. Each panel also shows the static screening results for comparison. The gray regions correspond to $T_c<10^{-12}\EF$ ($T_c<10^{-14}\EF$) for dynamical (static) screening.}
	\label{Fig:phase-rs-D5-D10}
\end{figure}

Nevertheless, the frequency dependence of Coulomb screening itself can contribute to pairing \cite{GalitskiVM2003,CaiX2022,DasSarmaS2026,WangS2026}. Most of the existing studies of Kohn-Luttinger SC in rhombohedral graphene ignore the dynamical effect, basically in the spirit of the original Kohn-Luttinger work where Friedel oscillations are the key ingredient.  The common argument for the static screening approximation is that dynamical features occur on the scale of the Fermi energy ($E_F$), so the qualitative conclusions based on static screening likely remain valid. However, for narrow-band systems like rhombohedral graphene, this approximation may not be valid because $E_F$ may not be the largest energy scale. When several pairing channels compete, does the chirality favored by static screening survive the frequency dependence of the Coulomb interaction?

In this Letter, we point out that the transition temperature ($T_c$) and the leading pairing symmetry depend strongly on the dynamical effects of screening. Thus, static screening can give an inaccurate $T_c$ and even predict the wrong pairing symmetry.
We study a two-dimensional (2D) single-flavor metal with tunable Berry curvature and treat the screened Coulomb interaction within the random phase approximation (RPA). Retaining independent radial momenta in the interaction, we solve the linearized Eliashberg equation with quasiparticle renormalization and construct phase diagrams as functions of Berry curvature for representative frequency cutoffs, as shown in Fig.~\ref{Fig:phase-rs-D5-D10}. Remarkably, pairings that are different from the static-screening predictions can arise when the frequency cutoff is of order $E_F$. We then investigate the dynamical screening mechanism in rhombohedral tetralayer graphene and demonstrate a dynamical reversal of pairing chirality, i.e., $p_-$ (analogous to $L=-1$) pairing from static screening and $p_+$ (analogous to $L=+1$) pairing from dynamical screening with a frequency cutoff comparable to the Coulomb energy. These results highlight the role of retardation in Coulomb-driven pairing and its relevance to quarter-metal superconductivity in rhombohedral graphene multilayers \cite{HanT2025a,KalantreSS2026a,HuaZ2026,ZhengC2026}.

\textit{Model.---} We consider 2D single-flavor electrons with a circular Fermi surface.
For simplicity, we take the dispersion $E_{\vex{k}}=|\vex{k}|^2/(2m)$, where $m$ is
the effective mass. The Fermi momentum $k_F$ sets $\EF=k_F^2/(2m)$ and the
density of states is $\rho_0=m/(2\pi)$. The model here should be regarded as a simplified description of a single-flavor active band in a multiband system (e.g., the spin- and valley-polarized metal in electron-doped rhombohedral graphene). Quantum geometry affects the density operator and the interaction, as discussed below. We use $\hbar=k_B=1$ throughout.

The electrons interact through the Coulomb potential in the presence
of two symmetric metallic gates. Each gate lies a distance $d_M$ from
the electron plane, so the gate-to-gate separation is $2d_M$.
For a dielectric constant $\epsilon$, the bare interaction is
$V_{\vex{q}}=\frac{2\pi e^2}{\epsilon|\vex{q}|}\tanh(|\vex{q}|d_M)$.
The gates cut off the long-wavelength Coulomb divergence, giving
$V_{\vex{q}\rightarrow 0}=2\pi e^2d_M/\epsilon$. We use the
dimensionless parameters $r_s=2me^2/(\epsilon k_F)$ (Wigner-Seitz radius) and $D=k_Fd_M$ (gate-to-gate distance divided by the mean interparticle distance)
to specify the interaction strength and gate distance. In this work, we focus on $r_s\gg 1$ and $D>1$, reminiscent of the quarter-metal SC in rhombohedral graphene experiments \cite{HanT2025a,KalantreSS2026a,HuaZ2026,ZhengC2026}. The characteristic Coulomb energy ($E_C$) can be estimated from the ungated interaction for $D>1$, giving $E_C=(r_s/2)E_F$.

The interacting single-flavor electrons can be described by the imaginary-time action
$\mathcal S_0+\mathcal S_I$, where
\begin{subequations}
\begin{align}
  \mathcal S_0&=T\sum_{\omega_n,\vex{k}}
    \bar c_{\omega_n \vex{k}}(-i\omega_n+\tilde E_{\vex{k}})c_{\omega_n \vex{k}},\label{Eq:model-free-action}\\
  \mathcal S_I&=\frac{T}{2\mathcal A}\sum_{\nu_n,\vex{q}}
    V_{\vex{q}}\,n(\nu_n,\vex{q})n(-\nu_n,-\vex{q}).
    \label{Eq:model-interaction-action}
\end{align}
\end{subequations}
Here $c_{\omega_n \vex{k}}$ is the fermionic field, $T$ is the temperature, $\tilde{E}_{\vex{k}}=E_{\vex{k}}-E_F$, and $\mathcal A$ is
the 2D area. $\omega_n$ and $\nu_n$ correspond to the fermionic
and bosonic Matsubara frequencies, respectively. The density is given by
\begin{align}
  n(\nu_n,\vex{q})=T\sum_{\omega_m,\vex{k}}
    \mathcal F_{\vex{k},\vex{k}+\vex{q}}\,
    \bar c_{\omega_m \vex{k}}c_{\omega_m+\nu_n \vex{k}+\vex{q}},
  \label{Eq:model-density}
\end{align}
where $\mathcal F_{\vex{k},\vex{k}'}$ is the form factor from projection
onto the active band. We consider
the ideal uniform-curvature form factor \cite{TanT2024a,May-MannJ2026a,JahinA2026,ChouYZ2026f,TuYT2026,BernevigBA2025} described by
\begin{align}
  \mathcal F_{\vex{k},\vex{k}'}=
  e^{-\frac{\mathcal B}{4}|\vex{k}-\vex{k}'|^2
     -\frac{i\mathcal B}{2}(\vex{k}\times\vex{k}')\cdot\hat z},
  \label{Eq:model-form-factor}
\end{align}
where $\mathcal B$ is the parameter associated with the Berry curvature. Without loss of generality, we take $\mathcal B\geq0$. This form factor has the same structure as that in
the lowest Landau level: its magnitude suppresses large momentum
transfers, while its phase encodes the Berry curvature. We treat $\mathcal{B}$ as a tunable parameter and study its influence on pairing.

\textit{Random phase approximation.---} At a finite electron density, the Coulomb interaction is screened through the particle-hole polarization and thus becomes frequency dependent. The resulting interaction is described by
\begin{align}
 \nonumber\mathcal S_W=&\frac{T^3}{2\mathcal A}
 \sum_{\substack{\omega_n,\omega_{n'},\nu_m\\\vex{k},\vex{k}',\vex{q}}}
 W(\nu_m,\vex{q})\mathcal F_{\vex{k},\vex{k}+\vex{q}}
 \mathcal F_{\vex{k}',\vex{k}'-\vex{q}}\\
 &\times\bar c_{\omega_n \vex{k}}\bar c_{\omega_{n'} \vex{k}'}
 c_{\omega_{n'}-\nu_m \vex{k}'-\vex{q}}
 c_{\omega_n+\nu_m \vex{k}+\vex{q}}.
 \label{Eq:S_W}
\end{align}
Here $W(\nu_n,\vex{q})$ is the screened Coulomb interaction.
Summing the particle-hole polarization bubbles within the RPA gives
\begin{align}
  W(\nu_n,\vex{q})
  =\frac{V_{\vex{q}}}
    {1+V_{\vex{q}}\Pi_{\mathcal B}(\nu_n,\vex{q})},
  \label{Eq:screening}
\end{align}
where 
\begin{align}
	\Pi_{\mathcal B}(\nu_n,\vex{q})
	=e^{-\mathcal B|\vex{q}|^2/2}\Pi_0(\nu_n,\vex{q}),
	\label{Eq:model-polarization}
\end{align}
and $\Pi_0$ is the $\mathcal{B}=0$ single-flavor 2D Lindhard
function~\cite{SternF1967}, with the convention
$\Pi_0(0,\vex{q})>0$. The net effect of the form factors is an exponential suppression of the polarization at large momentum transfers, controlled by $\mathcal{B}$. 

At a fixed momentum, $W(\nu_n,\vex{q})$ approaches the unscreened value $V_{\vex{q}}$ as
$|\nu_n|\to\infty$, whereas $W(0,\vex{q})$ is the statically screened
interaction. We use the zero-temperature polarization while retaining its full
transfer-frequency dependence. This approximation is valid for temperatures much smaller than the Fermi temperature. The zero-temperature polarization
is summarized in Appendix~\ref{Sec:EM-screening}.

\textit{Exchange and pairing interactions.---} For SC problems, the primary many-body effects of the screened Coulomb interaction are the normal-state self-energy and pairing, corresponding to the exchange and BCS channels, respectively. Thus, we can approximate the screened Coulomb interaction as $\mathcal{S}_W\approx\mathcal{S}_{W}^{(\text{ex})}+\mathcal{S}_{W}^{\rm (BCS)}$, where
\begin{subequations}
 \begin{align}
 \mathcal S_W^{(\text{ex})}\!\!=&\frac{-T^3}{2\mathcal A}\!\!\!
 \sum_{\substack{\omega_n,\omega_{m}\\\vex{k},\vex{k}'}}\!\!\!
 \mathcal V^{(\text{ex})}_{\vex{k},\vex{k}'}\!(\omega_n\!-\!\omega_{m})\bar c_{\omega_n \vex{k}}\bar c_{\omega_{m} \vex{k}'}
 c_{\omega_n \vex{k}}c_{\omega_{m} \vex{k}'},\\
 \mathcal S_W^{\rm (BCS)}\!\!=&\frac{-T^3}{2\mathcal A}\!\!\!
 \sum_{\substack{\omega_n,\omega_{m}\\\vex{k},\vex{k}'}}\!\!\!
 \mathcal V^{\rm (BCS)}_{\vex{k},\vex{k}'}\!(\omega_n\!-\!\omega_{m})\bar c_{\omega_n \vex{k}}\bar c_{-\omega_n -\vex{k}}
 c_{-\omega_{m} -\vex{k}'}c_{\omega_{m} \vex{k}'},
 \end{align}
\end{subequations}
where $\mathcal V^{(\text{ex})}_{\vex{k},\vex{k}'}(\nu_n)=-W(\nu_n,\vex{k}-\vex{k}')\mathcal F_{\vex{k},\vex{k}'}\mathcal F_{\vex{k}',\vex{k}}$ and $\mathcal V^{\rm (BCS)}_{\vex{k},\vex{k}'}(\nu_n)=-W(\nu_n,\vex{k}-\vex{k}')\mathcal F_{\vex{k},\vex{k}'}\mathcal F_{-\vex{k},-\vex{k}'}$. The minus-sign convention here is useful for SC discussions. Notably, the interactions in different channels carry distinct combinations of form factors, which can be written as
\begin{subequations}\label{Eq:FF}
	\begin{align}
		\label{Eq:FF1}\mathcal F_{\vex{k},\vex{k}'}\mathcal F_{\vex{k}',\vex{k}}=&e^{-\frac{\mathcal{B}}{2}|\vex{k}-\vex{k}'|^2},\\
		\label{Eq:FF2}\mathcal F_{\vex{k},\vex{k}'}\mathcal F_{-\vex{k},-\vex{k}'}=&e^{-\frac{\mathcal{B}}{2}|\vex{k}-\vex{k}'|^2}e^{i\mathcal{B}kk'\sin\left(\theta_{\vex{k}}-\theta_{\vex{k}'}\right)},
	\end{align}
\end{subequations} 
where $k$ and $\theta_{\vex{k}}$ ($k'$ and $\theta_{\vex{k}'}$) give the magnitude and polar angle of $\vex{k}$ ($\vex{k}'$), with the angle measured from the $x$ axis. The phase factor in Eq.~\eqref{Eq:FF2} breaks the degeneracy of the two chiralities, generically resulting in chiral pairing.

With the results above and the rotational invariance of our model, the exchange and pairing interactions have the following exact angular momentum decompositions
\begin{subequations}\label{Eq:Int_decoupling_L}
	\begin{align}
		\label{Eq:V_ex_L}\mathcal{V}^{(\text{ex})}_{\vex{k},\vex{k}'}(\nu_n)\!=&\sum_Le^{iL(\theta_{\vex{k}}-\theta_{\vex{k}'})}\mathcal V^{(\text{ex})}_L(\nu_n;k,k'),\\
		\label{Eq:V_BCS_L}\mathcal{V}^{(\mathrm{BCS})}_{\vex{k},\vex{k}'}(\nu_n)\!=&\sum_Le^{iL(\theta_{\vex{k}}-\theta_{\vex{k}'})}\mathcal V^{(\rm BCS)}_L(\nu_n;k,k'),
	\end{align}
\end{subequations}
where $L$ denotes the angular momentum. See Appendix~\ref{Sec:EM-projections} for a detailed discussion.
The interactions $\mathcal{V}^{(\text{ex})}_L(\nu_n;k,k')$ and $\mathcal{V}^{(\rm BCS)}_L(\nu_n;k,k')$ in Eq.~\eqref{Eq:Int_decoupling_L} contain all the information needed for the associated scattering channels, beyond the Fermi-surface-averaged treatment (e.g., Ref.~\cite{ChouYZ2026f}). Since angular momentum $L$ is a good quantum number, the 2D scattering problem for a given $L$ is effectively one-dimensional. The normal-state self-energy is determined by $\mathcal V^{(\text{ex})}_{L=0}(\nu_n;k,k')$, while pairing in the angular momentum channel $L$ is determined by $\mathcal V^{(\rm BCS)}_{L}(\nu_n;k,k')$. In the circular model, we restrict the calculation to even-frequency pairing (see Ref.~\cite{LinderJ2019} for odd-frequency pairing), so only odd $L$ enter. 

\begin{figure}[t]
	\centering
	\includegraphics[width=0.4\textwidth,keepaspectratio]
	{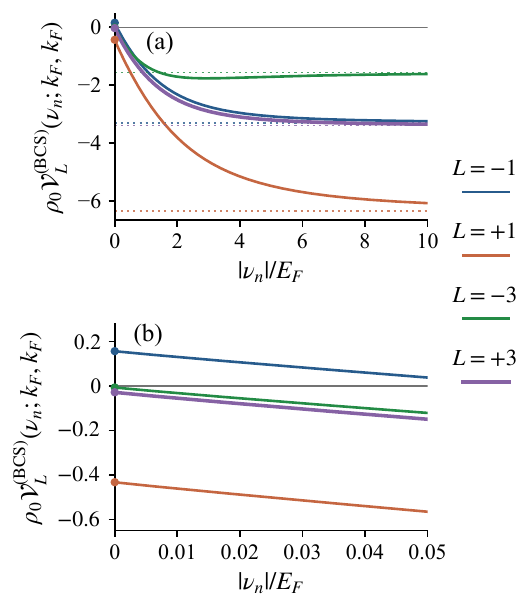}
	\caption{Projected pairing interactions at $r_s=16$, $D=5$, and
		$b=1$, using $T=0$ RPA screening. Positive
		$\rho_0\mathcal V_L^{(\mathrm{BCS})}$ denotes attraction.
		(a) Frequency dependence for $L=\pm1,\pm3$ through
		$|\nu_n|=10\EF$. Dotted lines show the instantaneous repulsion (unscreened values).
		(b) Enlargement near zero frequency,
		$0\leq|\nu_n|/\EF\leq0.05$.
		Colored dots mark the static interactions
		$\rho_0\mathcal V_L^{(\mathrm{BCS})}(0)$.}
	\label{Fig:pairing-potentials}
\end{figure}

In Fig.~\ref{Fig:pairing-potentials}, we plot the pairing potentials $\mathcal{V}^{(\rm BCS)}_L(\nu_n;k_F,k_F)$ (corresponding to projection onto the Fermi surface) for $L=\pm1,\pm3$ with $r_s=16$, $D=5$, and $b=1$. All the pairing channels manifest a characteristic frequency dependence similar to the Bogoliubov-Tolmachov-Morel-Anderson pairing potential \cite{MorelP1962,BogoljubovNN1958}, showing competition between retarded attraction and instantaneous repulsion. In particular, each pairing interaction peaks at $\nu_n=0$ and approaches its unscreened value as $|\nu_n|\rightarrow \infty$. These characteristic features are generic to the dynamically screened interaction, independent of $r_s$, $D$, or $b$. Static screening suggests an attractive pairing interaction for $L=-1$ (positive in Fig.~\ref{Fig:pairing-potentials}), and the other displayed channels are all repulsive (negative in Fig.~\ref{Fig:pairing-potentials}). The dominance of $L=-1$ pairing corresponds to the negative-chirality prediction in the literature \cite{YangH2025a,May-MannJ2026a,TavakolO2026,JahinA2026,GallegosCA2026}. However, incorporating the dynamical effect can substantially alter $T_c$ (through the Morel-Anderson renormalization \cite{MorelP1962}, i.e., the $\mu^*$ effect) and lead to a different dominant pairing symmetry. Next, we extract $T_c$ and the leading pairing symmetry using the linearized Eliashberg equations.

\textit{Linearized Eliashberg equation.---} To incorporate the frequency dependence, we adopt the Eliashberg formalism for SC \cite{EliashbergGM1960,ChubukovAV2020}, focusing on even-frequency, odd-parity pairing. In our model with rotational symmetry, pairing channels with different angular momenta are decoupled. We use $\mathcal{V}^{(\text{ex})}_{0}$ and $\mathcal{V}^{(\text{BCS})}_{L}$ in the following discussion. See the Supplemental Material (SM)~\cite{SM} for a detailed derivation. Here, we summarize the main ideas and present the linearized gap equation.

To convert the radial-momentum representation into the energy representation, we write $k=k_F\sqrt{1+\mathcal E/\EF}$, where $\mathcal E=\tilde E_{\vex{k}}=E_{\vex{k}}-\EF$.
Similarly, $k'(\mathcal E')=k_F\sqrt{1+\mathcal E'/\EF}$ and $\mathcal E'=\tilde E_{\vex{k}'}$.
Here, we impose a symmetric energy window $\mathcal{E},\mathcal{E}'\in[-\Lambda',\Lambda']$ and set $\Lambda'=E_F$, corresponding to $0\leq k,k'\leq\sqrt{2}k_F$. We impose a hard cutoff on the fermionic Matsubara frequencies, $|\omega_n|,|\omega_m|\leq\Lambda$. 

Regardless of the presence of SC, the screened Coulomb interaction can produce a self-energy correction to the electron propagator through the exchange channel [i.e., $\mathcal{V}^{(\text{ex})}_L$ in Eq.~\eqref{Eq:V_ex_L}]. Since our model is rotationally invariant, only $L=0$ scattering is relevant. The frequency-odd component of the self-energy renormalizes the quasiparticle residue. We describe this renormalization using the Eliashberg factor $Z$, which is distinct from the quasiparticle residue $z$. The frequency-even component of the self-energy, denoted by $\chi$ in Eliashberg theory, can modify the dispersion. For simplicity, we retain only the Eliashberg $Z$ factor and set $\chi=0$. Including $Z$ in the gap equation can substantially change $T_c$~\cite{DasSarmaS2026a}. The renormalized normal-state propagator is given by
$G(\omega_n,\vex{k})=[i\omega_nZ(\omega_n,\mathcal E)-\mathcal E]^{-1}$. The factor $Z(\omega_n,\mathcal E)$ can be obtained by solving the self-consistent equation
\begin{align}
	\nonumber Z(\omega_n,\mathcal E)=&1+\frac{\rho_0T}{\omega_n}\!\!
	\sum_{|\omega_m|\leq\Lambda}\!\int_{-\Lambda'}^{\Lambda'}d\mathcal E'\bigg[\mathcal V_{0}^{(\text{ex})}(\omega_n-\omega_m;k,k')\\
	&\times
	\frac{\omega_mZ(\omega_m,\mathcal E')}
	{[\omega_mZ(\omega_m,\mathcal E')]^2+\mathcal E'^2}\bigg].\label{Eq:normal-Z}
\end{align}
Note that we have used the shorthand notation $k=k(\mathcal{E})$ and $k'=k'(\mathcal{E}')$ in the above expression. Equation~\eqref{Eq:normal-Z} is a two-dimensional self-consistent equation (energy and Matsubara frequency). Notably, the instantaneous part of $\mathcal V_0^{(\text{ex})}$ does not contribute to $Z(\omega_n,\mathcal E)$ because $Z(\omega_n,\mathcal E)=Z(-\omega_n,\mathcal E)$.

In the vicinity of $T_c$, the linearized gap equation for pairing in angular momentum channel $L$ takes the form
\begin{align}
\nonumber\eta_L\Phi_{L}(\omega_n,\mathcal E)
 =&\rho_0T\!\!\sum_{|\omega_m|\leq\Lambda}\!
 \int_{-\Lambda'}^{\Lambda'}d\mathcal E'\bigg[\mathcal V_{L}^{(\mathrm{BCS})}(\omega_n-\omega_m;k,k')\\
 &\times\frac{\Phi_{L}(\omega_m,\mathcal E')}
 {[\omega_mZ(\omega_m,\mathcal E')]^2+\mathcal E'^2}\bigg].\label{Eq:gap}
\end{align}
Here, $\eta_L$ is the pairing eigenvalue, $\Phi_{L}(\omega_n,\mathcal E)=Z(\omega_n,\mathcal E)\Delta_{L}(\omega_n,\mathcal E)$ is the anomalous self-energy, and $\Delta_{L}(\omega_n,\mathcal E)$ is the physical gap function. The linearized gap equation can be viewed as an eigenvalue problem with the condition $\eta_L=1$. Note that the Eliashberg theory used here ignores vertex corrections, which may have noticeable effects, but including vertex corrections is beyond the scope of all theories of SC.. Our focus is on how the frequency cutoff influences the pairings, and the qualitative implication is unaffected by whether vertex corrections are present or not. (if the coupling is weak, vertex corrections are negligible quantitatively.)

We solve Eqs.~\eqref{Eq:normal-Z} and \eqref{Eq:gap} for odd-parity pairings with $|L|\le 11$ and identify the leading instability by monitoring the pairing eigenvalue $\eta_L$ in Eq.~\eqref{Eq:gap}. A frequency grid of size $N_\omega$ and an energy grid of size $N_{\mathcal{E}}$ are needed to solve Eqs.~\eqref{Eq:normal-Z} and \eqref{Eq:gap} numerically. In our model, the transition temperatures are typically much lower than $10^{-3}E_F$, corresponding to a full frequency grid with $N_{\omega}\sim 10^3$ or higher. Since the total grid size is $N_{\omega}N_{\mathcal{E}}$, solving the Eliashberg equations [Eqs.~\eqref{Eq:normal-Z} and \eqref{Eq:gap}] is a numerically demanding task. In this work, we adopt nonuniform grids \cite{DavydovA2020,AkashiR2022,LucreziR2024,BerthodC2026} for both frequency and energy. This choice allows us to extract $T_c<10^{-5}E_F$ efficiently. We set the $T_c$ resolution threshold to $10^{-12}E_F$. See SM~\cite{SM} for a discussion.

\begin{figure}[t]
	\centering
	\includegraphics[width=0.35\textwidth,keepaspectratio]
	{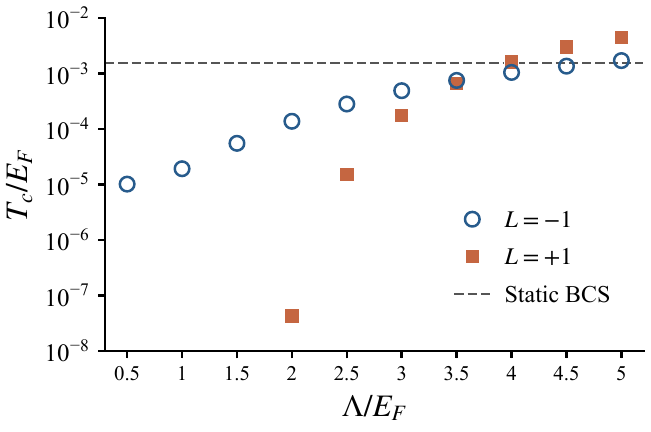}
	\caption{Pairing onset temperatures versus frequency cutoff
		$\Lambda/\EF$ at $r_s=16$, $D=5$, and $b=1$. The results are obtained by solving Eqs.~\eqref{Eq:normal-Z} and \eqref{Eq:gap} with $\Lambda'=\EF$ and $T=0$ RPA screening.
		Open blue circles and filled orange squares show the $L=-1$
		and $L=+1$ channels, respectively. The gray dashed line shows $T_c$ for static screening, for which the leading channel is $L=-1$. The cutoff grid matches that of Fig.~\ref{Fig:phase-rs-D5-D10}.
		At $\Lambda/\EF=0.5,1,1.5$, the $L=+1$ onsets lie below
		the tested $10^{-12}\EF$ floor and are outside the displayed
		range $T_c/\EF\geq10^{-8}$.}
	\label{Fig:Tc-cutoff-competition}
\end{figure}

\textit{Transition temperature and pairing symmetry.---} In Fig.~\ref{Fig:Tc-cutoff-competition}, we plot $T_c$ obtained by solving Eqs.~\eqref{Eq:normal-Z} and \eqref{Eq:gap} for several values of the frequency cutoff $\Lambda$ at $r_s=16$, $D=5$, and $b=1$. The transition temperature grows monotonically with $\Lambda$, but at $\Lambda=0.5E_F$ it is roughly two orders of magnitude lower than the static-screening result [obtained from solving Eq.~\eqref{Eq:EM-static-gap}]. The substantial $T_c$ suppression due to dynamical screening with $\Lambda=0.5E_F$ is an intrinsic dynamical effect. Static screening corresponds to the small $\nu_n=0$ peak in Fig.~\ref{Fig:pairing-potentials}, whereas dynamical screening samples a range of transfer frequencies $\nu_n$. Thus, the dynamical gap function generically changes sign and passes through zero (see Fig.~\ref{Fig:leading-gap-cutoffs}). For a sufficiently large $\Lambda$, the Morel-Anderson renormalization \cite{MorelP1962} can reduce the instantaneous repulsion and result in a higher $T_c$. Notably, $T_c$ exceeds the static-screening value for $\Lambda=5E_F$.

The significant $\Lambda$ dependence of $T_c$ also suggests that the leading pairing symmetry may differ from the static-screening prediction. As shown in Fig.~\ref{Fig:Tc-cutoff-competition}, a transition occurs around $\Lambda=3.5E_F$.
For $\Lambda\le 3.5E_F$, the dominant pairing is $L=-1$, consistent with the static-limit calculations \cite{May-MannJ2026a,TavakolO2026,JahinA2026}. For $\Lambda\ge 4E_F$, $L=1$ becomes the leading instability. More generally, as demonstrated in Fig.~\ref{Fig:phase-rs-D5-D10}, a sufficiently large cutoff can lead to positive-chirality pairing (e.g., $L=1,3,5$) for the range of parameters we study in this work, and the transitions can occur at $\Lambda\approx E_F$. In addition, the phase diagrams depend strongly on the interaction parameters (unlike the static screening results in Fig.~\ref{Fig:phase-rs-D5-D10}), and a larger $r_s$ or $D$ noticeably shrinks the $L=-1$ region. 

Finally, we note that the largest energy scale in our theory is the characteristic Coulomb energy $E_C=(r_s/2)E_F$ because we consider $r_s\gg 1$ here. Thus, the frequency windows may span several times $E_F$, and the phases predicted at larger values of $\Lambda$ in Figs.~\ref{Fig:phase-rs-D5-D10} and \ref{Fig:Tc-cutoff-competition} are likely relevant. The physical cutoff also depends on the energy range over which the single-band model applies. Our findings point to a general feature that may invalidate predictions based on the static limit.

\textit{Discussion.---} We investigate SC due to the interplay between dynamical screening and quantum geometry in a single-flavor metal and find several key differences between the results for dynamical and static screening. Static screening favors negative chirality over a broad range of parameters. This preference persists as we vary the interaction strength and gate distance. In this work, we demonstrate that dynamical screening can favor positive chirality once $\Lambda$ reaches a few $E_F$, and the resulting phase diagram (tuned by $\Lambda$ and Berry curvature) depends strongly on interaction parameters.

We now discuss the implications for rhombohedral graphene multilayers \cite{HanT2025a,KalantreSS2026a,HuaZ2026,ZhengC2026}. We choose a filling near the van Hove bifurcation identified in Ref.~\cite{ChouYZ2025}. At this filling, the electron density $n_e$ gives a characteristic Coulomb energy $E_C=(e^2/\epsilon)\sqrt{\pi n_e}\simeq37$ meV, or $31E_F$ for $\epsilon=5$ [Eq.~\eqref{Eq:EM-tetra-energy}]. This estimate motivates our choice of frequency windows. In the following, we summarize the main findings. The numerical details are given in Appendix~\ref{Sec:EM-tetralayer} and the SM~\cite{SM}.

We use the tetralayer $\vex{k}\cdot\vex{p}$ model \cite{GhazaryanA2023,ChouYZ2025} with the RPA-screened Coulomb interaction. The same computational procedure is used for dynamical screening, with $Z$ determined self-consistently and $\chi=0$. At $d_M=30$ nm, static screening favors $p_-$ pairing (analogous to $L=-1$ in the circular model) with $T_c\simeq2.8$ K. Dynamical screening reverses the chirality to $p_+$ (analogous to $L=+1$ in the circular model) for a sufficiently large frequency cutoff, with $T_c\simeq0.46$ K at $\Lambda=16E_F$ and $1.07$ K at $\Lambda=31E_F$. Similar results are also found for $d_M=10$ nm and $d_M=50$ nm. These findings confirm that the pairing symmetry due to dynamical screening can differ from the static-screening prediction.

Finally, we discuss the quantitative uncertainties in our estimate of $T_c$. The discussions above seemingly suggest that dynamical screening can produce a $T_c$ comparable to the tetralayer experiments \cite{HanT2025a,KalantreSS2026a}. However, there are several outstanding issues for Coulomb-induced SC in this system. The most crucial issue is the vertex correction, which we ignore in this work. At the couplings considered here, there is no analogue of Migdal's theorem and no small parameter that suppresses vertex corrections, so our quantitative estimate of $T_c$ is uncontrolled~\cite{DasSarmaS2026}. Another potential issue is band renormalization. Hartree-Fock calculations typically predict band broadening \cite{Parra-MartinezG2025b}, which may suppress $T_c$. However, the $\vex{k}\cdot\vex{p}$ model incorporates several important interaction effects, making the naive application of band renormalization in the Eliashberg equations questionable. Lastly, the experiments \cite{HanT2025a} show an intermediate insulating state that separates two SC regimes, suggesting that charge density wave order may be important for understanding the SC in these systems \cite{GeierM2025a,ZhaoJY2026a}. These issues are critical for quantitative estimates of $T_c$. Regardless of these quantitative issues, we expect the qualitative conclusion of this work to hold, namely that dynamical screening determines the pairing symmetry and can yield a different symmetry from that predicted by static screening, making the static approximation unreliable in principle.

\begin{acknowledgments}
	We thank Jay Sau for useful discussions. This work is supported by the Laboratory for Physical Sciences. Y.-Z.C. thanks OpenAI for providing research access to ChatGPT and Codex through the Academic Researchers Program.
	
	Y.-Z.C. used OpenAI’s ChatGPT and Codex (models 6.0 Astra and 6.2 Astra) to assist with analytical derivations, writing code, performing numerical analysis, preparing figures, and revising the manuscript. The authors take full responsibility for the content of this work.
\end{acknowledgments}
\hypersetup{linkcolor=blue,citecolor=blue,urlcolor=blue}

\bibliography{ABCA_SC}

\onecolumngrid
\clearpage
\twocolumngrid
\begingroup
\section*{End Matter}

\EMappendix{Zero-temperature screening}
\label{Sec:EM-screening}
For the single-flavor parabolic band at $T=0$, the dimensionless polarization
 is given by~\cite{SternF1967}
\begin{align}
 P_0(u,x)\equiv\frac{\Pi_0(\nu_n,\vex{q})}{\rho_0}
 &=1-\frac{\operatorname{Re}\sqrt{(x^2+iu)^2-4x^2}}{x^2},
 \label{Eq:EM-polarization}
\end{align}
where $u=|\nu_n|/\EF$ and $x=|\vex{q}|/k_F>0$. For $z=x^2+iu$,
we choose the root analytic in the upper half-plane with
$\sqrt{z^2-4x^2}\sim z$ at large $|z|$. Taking $u\to0^+$ gives
\begin{align}
 P_0(0,x)&=
 \begin{cases}
  1,&0<x\leq2,\\
  1-\sqrt{1-4/x^2},&x>2.
 \end{cases}
 \label{Eq:EM-static-polarization}
\end{align}
The uniform static limit gives $P_0(0,0)=1$, while
$P_0(u,0)=0$ at every $u>0$.

The density form factor in Eq.~\eqref{Eq:model-polarization}
multiplies this response by $e^{-bx^2/2}$, with $b=\mathcal Bk_F^2$.
Equation~\eqref{Eq:screening} then gives
\begin{align}
 \rho_0 W(\nu_n,\vex{q})
 &=\left[\frac{2x}{r_s\tanh(Dx)}+e^{-bx^2/2}P_0(u,x)\right]^{-1}.
 \label{Eq:EM-RPA}
\end{align}
The first term in brackets tends to $2/(r_sD)$ as $x\to0$.
At fixed $x>0$, $P_0(u,x)\to0$ as $u\to\infty$, so
$W(\nu_n,\vex{q})$ approaches the bare gated interaction
$V_{\vex{q}}$. The circular-model calculations use this
reference-band response at $T=0$ for all pairing temperatures.

\EMappendix{Angular-momentum projections}
\label{Sec:EM-projections}
Let $\vex{q}=\vex{k}-\vex{k}'$ and
$\theta=\theta_{\vex{k}}-\theta_{\vex{k}'}$. For arbitrary radii $k$ and $k'$,
\begin{align}
 q^2=k^2+k'^2-2kk'\cos\theta,\qquad
 (\vex{k}\times\vex{k}')\cdot\hat z=-kk'\sin\theta.
 \label{Eq:EM-transfer}
\end{align}
Projecting the form-factor products in Eq.~\eqref{Eq:FF}
against $e^{-iL\theta}$ gives
\begin{align}
 \mathcal V_L^{(\text{ex})}(\nu_n;k,k')
 &=-\int_0^{2\pi}\frac{d\theta}{2\pi}\,
   W(\nu_n,\vex{q})e^{-\mathcal Bq^2/2}\cos(L\theta),
 \label{Eq:EM-normal-projection}\\
 \mathcal V_L^{(\mathrm{BCS})}(\nu_n;k,k')
 &=-\int_0^{2\pi}\frac{d\theta}{2\pi}\,
   W(\nu_n,\vex{q})e^{-\mathcal Bq^2/2}
   \nonumber\\
 &\qquad\times\cos[\mathcal Bkk'\sin\theta-L\theta].
 \label{Eq:EM-Cooper-projection}
\end{align}
The imaginary parts vanish under $\theta\to2\pi-\theta$.
Both projections are even in $\nu_n$ and symmetric under interchange of $k$ and $k'$. The extra
phase in the Cooper overlap distinguishes opposite windings.

In Fig.~\ref{Fig:pairing-potentials}, we set $k=k'=k_F$, giving the Fermi-surface projection of the pairing interaction  
\begin{align}
  \nonumber&\mathcal V_L^{(\mathrm{BCS})}(\nu_n;k_F,k_F)\\
 =&-\!\int_0^{2\pi}\!\frac{d\theta}{2\pi}\,W(\nu_n,\vex{q})
  e^{-b(1-\cos\theta)}\cos(b\sin\theta-L\theta).
 \label{Eq:projection}
\end{align}
The Cooper overlap contains only nonnegative Fourier indices, as seen from its expansion
\begin{align}
 e^{-b(1-\cos\theta)+ib\sin\theta}
 &=e^{-b}\sum_{j=0}^{\infty}\frac{b^j}{j!}e^{ij\theta}.
 \label{Eq:EM-Cooper-form-factor-series}
\end{align}
The scalar interaction depends on $\theta$ through $q=2k_F|\sin(\theta/2)|$,
so its harmonics obey
\begin{align}
 W_j(\nu_n;k_F)&=\int_0^{2\pi}\frac{d\theta}{2\pi}\,
 W(\nu_n,\vex{q})e^{-ij\theta}=W_{-j}(\nu_n;k_F).
 \label{Eq:EM-scalar-harmonics}
\end{align}
Combining the two expansions gives
\begin{align}
 \mathcal V_L^{(\mathrm{BCS})}(\nu_n;k_F,k_F)
 &=-e^{-b}\sum_{j=0}^{\infty}\frac{b^j}{j!}W_{L-j}(\nu_n;k_F).
 \label{Eq:EM-harmonic-convolution}
\end{align}
Opposite windings thus sample different harmonics even when $W$ is
static. Replacing $W$ by $V_{\vex{q}}$ gives the instantaneous limit.

\begin{figure}[tb]
	\centering
	\includegraphics[width=0.35\textwidth,keepaspectratio]
	{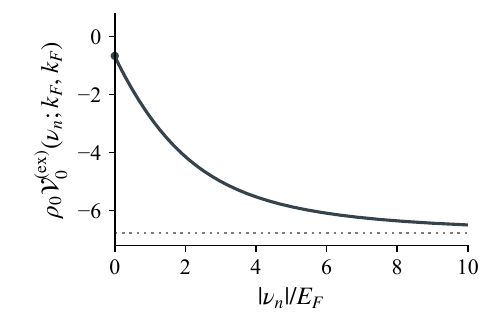}
	\caption{Normalized exchange interaction
		$\rho_0\mathcal V_0^{(\text{ex})}(\nu_n;k_F,k_F)$ versus
		$|\nu_n|/\EF$ for $r_s=16$, $D=5$, and $b=1$, using $T=0$
		RPA screening. The dot marks the static value, and the dotted
		line marks the instantaneous value.}
	\label{Fig:exchange-frequency}
\end{figure}

\begin{figure}[!htb]
	\centering
	\includegraphics[width=0.35\textwidth,keepaspectratio]
	{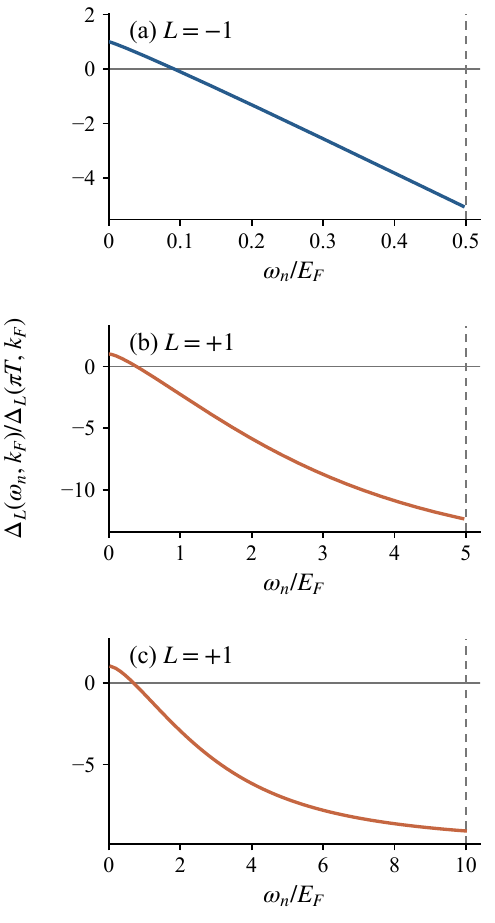}
	\caption{Physical gap $\Delta_L(\omega_n,0)/\Delta_L(\pi T,0)$
		at $k=k_F$ ($\mathcal E=0$), near the leading onset
		for $r_s=16$, $D=5$, and $b=1$. Panels (a)--(c) show
		$(\Lambda/\EF,L)=(0.5,-1)$, $(5,+1)$, and $(10,+1)$,
		respectively, for $\Lambda'=\EF$ and $T=0$ RPA screening.
		Only positive fermionic frequencies are shown. The dashed
		vertical lines mark $\Lambda$.}
	\label{Fig:leading-gap-cutoffs}
\end{figure}

\EMappendix{Exchange interaction}
\label{Sec:EM-exchange-frequency}
The dimensionless exchange interaction in
Fig.~\ref{Fig:exchange-frequency} decreases from $-0.666$ at
$\nu_n=0$ toward $-6.787$ as $|\nu_n|$
increases. The instantaneous term cancels between positive and
negative internal frequencies in Eq.~\eqref{Eq:normal-Z}.
Only the frequency-dependent part of the exchange interaction
contributes to $Z$ (see Eqs.~\eqref{Eq:SM-full-radial-sN}--\eqref{Eq:SM-full-radial-lambdaN}
in the SM~\cite{SM}).

\EMappendix{Frequency dependence of the gap}
\label{Sec:EM-gap-frequency}
Figure~\ref{Fig:leading-gap-cutoffs} shows the physical gap
$\Delta_L=\Phi_L/Z$ at the Fermi radius, obtained from
Eqs.~\eqref{Eq:normal-Z} and~\eqref{Eq:gap} with self-consistent $Z$
and $\chi=0$. The three profiles are normalized at $\omega_0=\pi T$
near their respective onsets, $T/\EF\simeq 1.02\times10^{-5}$,
$4.52\times10^{-3}$, and $2.05\times10^{-2}$. Each even-frequency
gap changes sign as $|\omega_n|$ increases. For $L=+1$, linear
interpolation between adjacent Matsubara frequencies gives a zero
at $\omega/\EF\simeq0.39$ for $\Lambda/\EF=5$ and $0.69$ for
$\Lambda/\EF=10$.

\EMappendix{Static-screening reference}
\label{Sec:EM-static-reference}
For static screening, we use $W(0,\vex{q})$ at
every transfer frequency. The Matsubara frequency sum can be carried out analytically, giving the linearized static BCS gap equation~\cite{GeierM2025a,YangH2025a}
\begin{align}
 \eta_L(T)\Delta_L(\mathcal E)
 &=\rho_0\int_{-\Lambda'}^{\Lambda'}d\mathcal E'\,
   \mathcal V_L^{(\mathrm{BCS})}(0;k,k') \nonumber\\
 &\qquad\times\frac{\tanh(\mathcal E'/2T)}{2\mathcal E'}\,
   \Delta_L(\mathcal E').
 \label{Eq:EM-static-gap}
\end{align}
Here $k=k(\mathcal E)$ and $k'=k'(\mathcal E')$ are independent
radii, and $\Lambda'=E_F$ is the radial cutoff. The thermal weight
follows from summing over all fermionic Matsubara frequencies
(see Eq.~\eqref{Eq:SM-full-radial-static-sum} in the SM~\cite{SM}). The onset in channel $L$ occurs when
$\eta_L(T_c)=1$.

\EMappendix{Rhombohedral tetralayer graphene}
\label{Sec:EM-tetralayer}
For the spin- and valley-polarized metal at electron density
$n_e=5.24\times10^{11}\,\mathrm{cm}^{-2}$, a disk containing one electron
on average has radius $(\pi n_e)^{-1/2}=7.79$ nm. With $\epsilon=5$,
$e^2=1440$ meV\,nm, and $\EF=1.188$ meV, the characteristic Coulomb
energy is
\begin{align}
 E_C=\frac{e^2}{\epsilon}\sqrt{\pi n_e}
 \simeq 37~\mathrm{meV}\simeq31\EF .
 \label{Eq:EM-tetra-energy}
\end{align}
The gate distance $d_M$ enters the interaction through
$\tanh(|\vex{q}|d_M)$. We consider $d_M=10,30,50$ nm here.

At each temperature, we evaluate the intraband finite-temperature RPA interaction
$W_{\mathrm{tet}}$ and solve self-consistently for the normal-state
renormalization $Z$ at fixed $\mu$ with $\chi=0$. This gives the
propagator $G^{-1}(\omega_n,\vex{k})=i\omega_n Z(\omega_n,\vex{k})
-\tilde E_{\vex{k}}$, where $\tilde E_{\vex{k}}=E_{\vex{k}}-\mu$.
We use this same propagator to determine the anomalous self-energy
$\Phi_L$ in the two $C_3$ sectors containing $p_-$ ($L=-1$) and
$p_+$ ($L=+1$). The normal and pairing equations are
\begin{align}
 \nonumber&Z(\omega_n,\vex{k})=1+\frac{k_BT}{\omega_n}
 \sum_{|\omega_m|\leq\Lambda}\int_{\mathcal D}\frac{d^2\vex{k}'}{(2\pi)^2}\,
 \big|\langle u_{\vex{k}}|u_{\vex{k}'}\rangle\big|^2\\
 &\quad\times\operatorname{Im}\!\left[
 \frac{W_{\mathrm{tet}}(\omega_n-\omega_m,\vex{k}-\vex{k}';T)-V_{\vex{k}-\vex{k}'}}
      {i\omega_m Z(\omega_m,\vex{k}')-\tilde E_{\vex{k}'}}\right],
 \label{Eq:EM-tetra-Z}\\
 \nonumber&\eta_L(T)\Phi_L(\omega_n,\vex{k})\\
 \nonumber&\;=-k_BT\sum_{|\omega_m|\leq\Lambda}
   \int_{\mathcal D}\frac{d^2\vex{k}'}{(2\pi)^2}\,
   W_{\mathrm{tet}}(\omega_n-\omega_m,\vex{k}-\vex{k}';T)\\
 &\quad\times\langle u_{\vex{k}}|u_{\vex{k}'}\rangle
             \langle u_{-\vex{k}}|u_{-\vex{k}'}\rangle G(\omega_m,\vex{k}')G(-\omega_m,-\vex{k}')\,
             \Phi_L(\omega_m,\vex{k}').
 \label{Eq:EM-tetra-gap}
\end{align}
Here $|u_{\vex{k}}\rangle$ is the normalized Bloch spinor at
$\vex{K}+\vex{k}$. The domain $\mathcal D$ comprises momenta for which
at least one of the intravalley pair states at $\vex{K}\pm\vex{k}'$
lies within $40$ meV of $\mu$. The instantaneous term $V_{\vex{q}}$
cancels in the sum over opposite fermionic frequencies in
Eq.~\eqref{Eq:EM-tetra-Z}. The full $W_{\mathrm{tet}}$ enters
Eq.~\eqref{Eq:EM-tetra-gap}.

The first eigenvalue $\eta_L(T)$ to reach or cross unity on cooling
determines the leading sector and its $T_c$. Table~\ref{Tab:EM-tetra-onsets}
shows that static screening favors $p_-$ at all three gate distances.
Dynamical screening favors $p_+$ at both cutoffs, and increasing $d_M$
from 10 to 50 nm boosts $T_c$ by more than a factor of 2 in each case. The $p_+$ and $p_-$ sectors are analogous to the $p_x+ip_y$ and $p_x-ip_y$ pairing channels, respectively. Under a counterclockwise rotation by $2\pi/3$ about the valley center, their gap functions acquire phases $e^{\pm 2\pi i/3}$. Angular harmonics whose $L$ values differ by three can mix within each sector due to the discrete rotational symmetry of rhombohedral graphene multilayers.

\begin{table}[b]
 \caption{Pairing onsets $T_c$ (K) in tetralayer graphene.
 Each column heading gives the leading sector.}
 \label{Tab:EM-tetra-onsets}
 \centering
 \begin{tabular}{c|c|c|c}
 \hline\hline
 $d_M$ (nm) & Static BCS & $\Lambda=16\EF$ & $\Lambda=31\EF$\\
            & $p_-$      & $p_+$           & $p_+$\\
 \hline
 10 & 2.82 & 0.161 & 0.517\\
 30 & 2.82 & 0.46  & 1.07\\
 50 & 2.82 & 0.55  & 1.19\\
 \hline\hline
 \end{tabular}
\end{table}

\par
\onecolumngrid
\endgroup

\clearpage
\onecolumngrid
\pdfbookmark[0]{Supplemental Material}{supplement}
\begin{center}
  {\large Pairing from dynamical screening in a single-flavor metal with Berry curvature\par}
  \vspace{4pt}
  {\large SUPPLEMENTAL MATERIAL\par}
\end{center}

\setcounter{section}{0}
\setcounter{secnumdepth}{2}
\setcounter{equation}{0}
\renewcommand{\theequation}{S\arabic{equation}}
\renewcommand{\theHequation}{supp.\arabic{equation}}
\renewcommand{\theHsection}{supp.\arabic{section}}
\setcounter{figure}{0}
\renewcommand{\thefigure}{S\arabic{figure}}
\renewcommand{\theHfigure}{supp.\arabic{figure}}
\setcounter{table}{0}
\renewcommand{\thetable}{S\arabic{table}}
\renewcommand{\theHtable}{supp.\arabic{table}}

\section{Full-radial Eliashberg equations}
\label{Sec:SM-full-radial}

\subsection{Effective action and saddle-point equations}
\label{Sec:SM-path-integral}

We derive the normal self-energy and the pairing equation from the screened
interaction in Eq.~\eqref{Eq:S_W}. We keep the exchange and Cooper (BCS) channels
of the main text. We use the Hubbard--Stratonovich construction of
Refs.~\cite{ProtterM2021,YuzbashyanEA2022,ChouYZ2022b}, holding the RPA interaction $W$
fixed in the variation. The two interaction kernels are
\begin{align}
 \mathcal V^{(\text{ex})}_{\vex{k},\vex{k}'}(\nu_n)
 &=-W(\nu_n,\vex{k}-\vex{k}')\,|\mathcal F_{\vex{k},\vex{k}'}|^2,
 \label{Eq:SM-HS-normal-kernel}\\
 \mathcal V^{(\mathrm{BCS})}_{\vex{k},\vex{k}'}(\nu_n)
 &=-W(\nu_n,\vex{k}-\vex{k}')\,
   \mathcal F_{\vex{k},\vex{k}'}\mathcal F_{-\vex{k},-\vex{k}'}.
 \label{Eq:SM-HS-pair-kernel}
\end{align}

To decouple these interactions, write the normal bilinear as
$N_{\omega_n\vex{k}}=\bar c_{\omega_n\vex{k}}c_{\omega_n\vex{k}}$ and the pair
bilinears as $P_{\omega_n\vex{k}}=c_{-\omega_n,-\vex{k}}c_{\omega_n\vex{k}}$
and $\bar P_{\omega_n\vex{k}}=\bar c_{\omega_n\vex{k}}\bar c_{-\omega_n,-\vex{k}}$.
With these orderings the two quartic terms give
\begin{align}
 \mathcal S_W^{(\text{ex})}+\mathcal S_W^{(\mathrm{BCS})}
 =\frac{T^3}{2\mathcal A}
   \left[N^{\mathsf T}\mathcal V^{(\text{ex})}N-\bar P\mathcal V^{(\mathrm{BCS})}P\right].
 \label{Eq:SM-HS-quartic}
\end{align}
Matrix multiplication here sums over all fermionic frequencies and momenta.
The matrix element joining $(\omega_n,\vex{k})$ and $(\omega_m,\vex{k}')$
is the corresponding kernel at the transfer frequency $\omega_n-\omega_m$.
The factor $1/2$ in the pair term counts each single-flavor pair once.

Introduce the normal field $\Sigma$ and the pair fields $\Phi,\bar\Phi$ by
inserting Gaussian integrals with the quadratic action
\begin{align}
 \mathcal S_{\rm B}=\frac{\mathcal A}{2T}
 \left[-\Sigma^{\mathsf T}[\mathcal V^{(\text{ex})}]^{-1}\Sigma
       +\bar\Phi[\mathcal V^{(\mathrm{BCS})}]^{-1}\Phi\right].
 \label{Eq:SM-HS-bosonic}
\end{align}
The inverses act on the interacting modes, with a convergent Gaussian
contour for each eigenvalue. The pair fields obey the same antisymmetry as $P$ under $(\omega_n,\vex{k})\mapsto(-\omega_n,-\vex{k})$.
Shift $\Sigma$ by $-(T^2/\mathcal A)\mathcal V^{(\text{ex})}N$, $\Phi$ by
$-(T^2/\mathcal A)\mathcal V^{(\mathrm{BCS})}P$, and $\bar\Phi$ by
$-(T^2/\mathcal A)\bar P\mathcal V^{(\mathrm{BCS})}$. Expanding the
squares generates terms of the opposite sign to Eq.~\eqref{Eq:SM-HS-quartic}.
The remaining fermion action is quadratic,
\begin{align}
 \mathcal S_{\rm HS}
 &=\mathcal S_0+\mathcal S_{\rm B}
    +T\Sigma^{\mathsf T}N-\frac{T}{2}(\bar P\Phi+\bar\Phi P).
 \label{Eq:SM-HS-action}
\end{align}

For a given $\Sigma$, write $G^{-1}(\omega_n,\vex{k})
=G_0^{-1}(\omega_n,\vex{k})-\Sigma(\omega_n,\vex{k})$, where
$G_0^{-1}(\omega_n,\vex{k})=i\omega_n-\tilde E_{\vex{k}}$.
In the Nambu basis $\Psi=(c_{\omega_n\vex{k}},\bar c_{-\omega_n,-\vex{k}})^{\mathsf T}$
and $\bar\Psi=(\bar c_{\omega_n\vex{k}},c_{-\omega_n,-\vex{k}})$,
the fermionic part of Eq.~\eqref{Eq:SM-HS-action} is
$(T/2)\sum_{\omega_n,\vex{k}}\bar\Psi[-\mathcal G^{-1}]\Psi$, with
\begin{align}
 -\mathcal G^{-1}(\omega_n,\vex{k})=
 \begin{pmatrix}
  -G^{-1}(\omega_n,\vex{k})&-\Phi(\omega_n,\vex{k})\\
  -\bar\Phi(\omega_n,\vex{k})&G^{-1}(-\omega_n,-\vex{k})
 \end{pmatrix}.
 \label{Eq:SM-HS-Nambu}
\end{align}
Integrating the Grassmann fields for each independent pair gives one Nambu determinant,
\begin{align}
 e^{-\mathcal S_{\rm eff}}
 =\int\mathcal D[\bar c,c]\,e^{-\mathcal S_{\rm HS}}
 &\propto e^{-\mathcal S_{\rm B}}\prod_{\omega_n>0,\,\vex{k}}
                      \det[-\mathcal G^{-1}(\omega_n,\vex{k})].
 \label{Eq:SM-HS-Grassmann-integral}
\end{align}
Taking the logarithm and restoring both signs of $\omega_n$ gives the factor
$1/2$ in the effective action. Dividing out the field-independent determinant, we obtain
\begin{align}
 \mathcal S_{\rm eff}=\mathcal S_{\rm B}
 -\frac12\sum_{\omega_n,\vex{k}}
 \ln\!\left[
 \frac{G^{-1}(\omega_n,\vex{k})G^{-1}(-\omega_n,-\vex{k})
       +\bar\Phi(\omega_n,\vex{k})\Phi(\omega_n,\vex{k})}
      {G_0^{-1}(\omega_n,\vex{k})G_0^{-1}(-\omega_n,-\vex{k})}\right].
 \label{Eq:SM-HS-effective}
\end{align}

We vary Eq.~\eqref{Eq:SM-HS-effective} with respect to $\Sigma$ and $\bar\Phi$.
The two terms in the normal variation are equal after relabeling
$(-\omega_n,-\vex{k})$. In the pair variation, differentiating $\bar\Phi\Phi$
gives $\Phi$. Using $\delta\ln\det M=\operatorname{Tr}(M^{-1}\delta M)$, we obtain
\begin{align}
 \frac{\delta\mathcal S_{\rm eff}}{\delta\Sigma(\omega_n,\vex{k})}
 &=-\frac{\mathcal A}{T}
 \bigl([\mathcal V^{(\text{ex})}]^{-1}\Sigma\bigr)_{\omega_n\vex{k}}
 +\mathcal G_{11}(\omega_n,\vex{k})=0,
 \label{Eq:SM-HS-normal-stationarity}\\
 2\frac{\delta\mathcal S_{\rm eff}}{\delta\bar\Phi(\omega_n,\vex{k})}
 &=\frac{\mathcal A}{T}
 \bigl([\mathcal V^{(\mathrm{BCS})}]^{-1}\Phi\bigr)_{\omega_n\vex{k}}
 -\mathcal G_{12}(\omega_n,\vex{k})=0 .
 \label{Eq:SM-HS-pair-stationarity}
\end{align}
To linearize these equations, we invert the Nambu matrix in Eq.~\eqref{Eq:SM-HS-Nambu} and obtain
\begin{align}
 \mathcal G_{11}(\omega_n,\vex{k})
 &=\left[G^{-1}(\omega_n,\vex{k})+
 \Phi(\omega_n,\vex{k})G(-\omega_n,-\vex{k})\bar\Phi(\omega_n,\vex{k})\right]^{-1},\\
 \mathcal G_{12}(\omega_n,\vex{k})
 &=\mathcal G_{11}(\omega_n,\vex{k})\,\Phi(\omega_n,\vex{k})G(-\omega_n,-\vex{k}).
 \label{Eq:SM-HS-anomalous-propagator}
\end{align}
At the onset $\mathcal G_{11}=G+O(|\Phi|^2)$, so the second line is linear
in $\Phi$ to leading order. Multiplying the stationary equations by the
respective interactions and taking
$\mathcal A^{-1}\sum_{\vex{k}'}\to\int d^2\vex{k}'/(2\pi)^2$ gives
\begin{align}
 \Sigma(\omega_n,\vex{k})
 &=T\sum_m\int\frac{d^2\vex{k}'}{(2\pi)^2}\,
 \mathcal V^{(\text{ex})}_{\vex{k},\vex{k}'}(\omega_n-\omega_m)\,G(\omega_m,\vex{k}'),
 \label{Eq:SM-HS-normal-saddle}\\
 \Phi(\omega_n,\vex{k})
 &=T\sum_m\int\frac{d^2\vex{k}'}{(2\pi)^2}\,
 \mathcal V^{(\mathrm{BCS})}_{\vex{k},\vex{k}'}(\omega_n-\omega_m)\,
 G(\omega_m,\vex{k}')G(-\omega_m,-\vex{k}')\Phi(\omega_m,\vex{k}').
 \label{Eq:SM-HS-pair-saddle}
\end{align}
The normal saddle fixes $G$ for all pairing channels. For the
instantaneous exchange the equal-time normal contraction gives the
occupation $n(\vex{k}')$. In the pair equation the product $GG\Phi$
changes sign under $(\omega_m,\vex{k}')\mapsto(-\omega_m,-\vex{k}')$.
Relabeling the exchanged term in the antisymmetrized vertex therefore
gives the same contribution as the direct term. The single-flavor
factor $1/2$ then leaves precisely the direct kernel in
Eq.~\eqref{Eq:SM-HS-pair-saddle}.

\subsection{Angular projection}
\label{Sec:SM-circular-angular-projection}

At every pairing temperature we use the circular-model RPA interaction
$W(\nu_n,\vex{q})$ from Eq.~\eqref{Eq:EM-RPA}, evaluated with the $T=0$ polarization.
The normal state is rotationally invariant. For a gap proportional to
$e^{iL\theta_{\vex{k}'}}$, set $\theta=\theta_{\vex{k}}-\theta_{\vex{k}'}$
in the angular integral. Equation~\eqref{Eq:V_BCS_L} gives
\begin{align}
 \int_0^{2\pi}\frac{d\theta_{\vex{k}'}}{2\pi}\,
 \mathcal V^{(\mathrm{BCS})}_{\vex{k},\vex{k}'}(\nu_n)
 e^{iL\theta_{\vex{k}'}} &=
 e^{iL\theta_{\vex{k}}}\mathcal V_L^{(\mathrm{BCS})}(\nu_n;k,k').
 \label{Eq:SM-full-radial-projections}
\end{align}
The same integral without the phase selects $\mathcal V_0^{(\text{ex})}$ in the
normal equation. The two angular interactions are given explicitly in
Appendix~\ref{Sec:EM-projections}. The two radii $k$ and $k'$ remain independent. For the parabolic dispersion,
\begin{align}
 k(\mathcal E)=k_F\sqrt{1+\mathcal E/\EF},\qquad
 \frac{k'\,dk'}{2\pi}&=\rho_0\,d\mathcal E',\qquad \rho_0=\frac{m}{2\pi}.
 \label{Eq:SM-full-radial-measure}
\end{align}
Here $\mathcal E=E_{\vex{k}}-\EF$ and $\mathcal E'=E_{\vex{k}'}-\EF$.
We set $\Lambda'=\EF$, so $-\EF\leq\mathcal E,\mathcal E'\leq\EF$ and
$0\leq k,k'\leq\sqrt{2}k_F$. This window applies to the self-energy
and gap equations. The polarization integral uses the full reference band.

\subsection{Radial Eliashberg equations}
\label{Sec:SM-working-equations}

Write the normal self-energy as
$\Sigma(\omega_n,\vex{k})=i\omega_n[1-Z(\omega_n,\mathcal E)]+\chi(\omega_n,\mathcal E)$,
with any constant shift absorbed into the chemical potential. We set
$\chi=0$ to keep the reference dispersion fixed and solve for the
frequency renormalization $Z$. Since $Z$ is real and even in frequency,
the dressed propagator obeys
\begin{align}
 G(\omega_m,\vex{k}')G(-\omega_m,-\vex{k}')
 &=\frac{1}{[\omega_mZ(\omega_m,\mathcal E')]^2+\mathcal E'^2},\\
 -\operatorname{Im}G(\omega_m,\vex{k}')
 &=\omega_m Z(\omega_m,\mathcal E')\,G(\omega_m,\vex{k}')G(-\omega_m,-\vex{k}').
 \label{Eq:SM-full-radial-pair-product}
\end{align}
The imaginary part of the normal propagator is odd, so the instantaneous
exchange cancels from the sum for $Z$ at each $k'$. Explicitly,
\begin{align}
 T\sum_{|\omega_m|\leq\Lambda}\mathcal V_0^{(\text{ex})}(\infty;k,k')\,
 \operatorname{Im}G(\omega_m,\vex{k}')&=0.
 \label{Eq:SM-full-radial-sN}
\end{align}
Here $\mathcal V_0^{(\text{ex})}(\infty;k,k')$ is the projection of the bare interaction.
Subtracting it before summing gives the same normal equation, with
\begin{align}
 \mathcal V_0^{(\text{ex})}(\nu_n;k,k')-\mathcal V_0^{(\text{ex})}(\infty;k,k')
 &=\int_0^{2\pi}\frac{d\theta}{2\pi}\,[V_{\vex{q}}-W(\nu_n,\vex{q})]e^{-\mathcal Bq^2/2},
 \qquad \vex{q}=\vex{k}-\vex{k}' .
 \label{Eq:SM-full-radial-lambdaN}
\end{align}
In the pair equation the propagator product is even and the full
$\mathcal V_L^{(\mathrm{BCS})}$ enters.

Taking $Z=1-\operatorname{Im}\Sigma/\omega_n$ in Eq.~\eqref{Eq:SM-HS-normal-saddle} and
projecting Eq.~\eqref{Eq:SM-HS-pair-saddle} onto angular momentum $L$ gives
\begin{align}
 Z(\omega_n,\mathcal E)
 &=1+\frac{\rho_0 T}{\omega_n}\sum_{|\omega_m|\leq\Lambda}\int_{-\Lambda'}^{\Lambda'}d\mathcal E'\,
 \mathcal V_0^{(\text{ex})}(\omega_n-\omega_m;k,k')
 \frac{\omega_m Z(\omega_m,\mathcal E')}{[\omega_m Z(\omega_m,\mathcal E')]^2+\mathcal E'^2},
 \label{Eq:SM-full-radial-Z}\\
 \eta_L(T)\Phi_L(\omega_n,\mathcal E)
 &=\rho_0 T\sum_{|\omega_m|\leq\Lambda}\int_{-\Lambda'}^{\Lambda'}d\mathcal E'\,
 \mathcal V_L^{(\mathrm{BCS})}(\omega_n-\omega_m;k,k')
 \frac{\Phi_L(\omega_m,\mathcal E')}{[\omega_m Z(\omega_m,\mathcal E')]^2+\mathcal E'^2}.
 \label{Eq:SM-full-radial-Phi}
\end{align}
These are Eqs.~\eqref{Eq:normal-Z} and~\eqref{Eq:gap} of the main text.
At each $T$ we first solve for $Z$, then find the largest eigenvalue
$\eta_L(T)$ in each odd-$L$, even-frequency channel. The physical gap is
$\Delta_L(\omega_n,\mathcal E)=\Phi_L(\omega_n,\mathcal E)/Z(\omega_n,\mathcal E)$.
The first eigenvalue to reach or cross unity on cooling determines the leading channel and $T_c$.

For the static comparison, $W(0,\vex{q})$ is independent of the two
fermionic frequencies. The same cancellation gives $Z=1$ and the gap
is frequency independent. Summing all fermionic frequencies gives
\begin{align}
 T\sum_{m=-\infty}^{\infty}\frac{1}{\omega_m^2+\mathcal E'^2}
 &=\frac{\tanh(\mathcal E'/2T)}{2\mathcal E'} .
 \label{Eq:SM-full-radial-static-sum}
\end{align}
The weight equals $1/(4T)$ at $\mathcal E'=0$. Inserting it in the
pairing equation gives the static radial gap equation, Eq.~\eqref{Eq:EM-static-gap},
with the same $\Lambda'$ and both radii retained.

\section{Numerical implementation and phase diagram}
\label{Sec:SM-numerics}

To construct the phase diagram in Fig.~\ref{Fig:phase-rs-D5-D10}, we solve
Eq.~\eqref{Eq:normal-Z} for $Z$ at each temperature and use the same $Z$
in Eq.~\eqref{Eq:gap} for every odd $L$ through $|L|=11$. The first
pairing eigenvalue to reach unity on cooling determines $T_c$ and the
leading channel. At low $T$, the Matsubara spacing $2\pi T$ is small
compared with $\Lambda$, while the pair propagator develops a narrow
peak at the Fermi surface. We therefore sum the lowest frequencies
individually, group the higher frequencies, and use a radial quadrature
that resolves the peak.

\subsection{Matsubara and radial quadratures}
\label{Sec:SM-full-radial-computation}

We first reduce the Matsubara sum to positive frequencies without approximation.
For $\omega_n>0$, the terms at $+\omega_m$ and $-\omega_m$ have transfers
$|\omega_n-\omega_m|$ and $\omega_n+\omega_m$, respectively. We therefore
define the sum and difference of the projected interaction $\mathcal V$ at these transfers,
\begin{align}
 [\mathcal V]_{nm}^{\pm}(k,k')
 &=\mathcal V(|\omega_n-\omega_m|;k,k')\pm\mathcal V(\omega_n+\omega_m;k,k'),
 \qquad \omega_n,\omega_m>0 .
 \label{Eq:SM-full-radial-folded-kernels}
\end{align}
The factor $\omega_m Z$ is odd in frequency, so the normal equation takes
the difference and the instantaneous exchange cancels. The even-frequency
$\Phi_L$ selects the sum in the pairing equation. The instantaneous Cooper
repulsion contributes once for each sign of $\omega_m$.

In the Matsubara sum, each positive frequency contributes $T$ times the
integrand evaluated at that frequency. We sum up to $N_\omega^{\rm exact}$
of the lowest positive frequencies individually. For the dynamical phase
diagram we set $N_\omega^{\rm exact}=80$. If at most 80 positive frequencies
lie within the cutoff, we use the full sum. Otherwise, we group the higher
frequencies. One node then represents a whole frequency interval, so its
contribution depends on the width of that interval. We write the factor
multiplying the integrand at node $n$ as $Tg_n$, where $g_n$ is dimensionless
and equals one for an individually retained frequency.

Let $N_\omega^{\rm full}$ count all positive Matsubara frequencies within
the cutoff and $N_\omega$ count the nodes used in the calculation.
The grouped interval runs from $\omega_-=2\pi T N_\omega^{\rm exact}$ to
$\omega_+=2\pi T N_\omega^{\rm full}$. We divide it into equal cells in
$\ln\omega$, using the smallest number for which the cell width
$h=\ln(\omega_+/\omega_-)/(N_\omega-N_\omega^{\rm exact})$ is at most $h_{\max}$.
Adjacent Matsubara frequencies are separated by $2\pi T$, so we approximate
$T\sum_m$ over the grouped interval by $\int d\omega/(2\pi)$.
Since $d\omega=\omega\,d\ln\omega$, the midpoint rule gives the frequency
and coefficient for cell $j$ (node $n=N_\omega^{\rm exact}+j$),
\begin{align}
 \bar\omega_j=\omega_-e^{(j+1/2)h},\qquad
 g_n=\frac{h\bar\omega_j}{2\pi T},\qquad j=0,\ldots,N_\omega-N_\omega^{\rm exact}-1 .
 \label{Eq:SM-log-frequency-quadrature}
\end{align}
The fermionic cutoff remains $\Lambda$. We tabulate the interaction up to
$2\Lambda$ to cover the transfer $\omega_n+\omega_m$ in Eq.~\eqref{Eq:SM-full-radial-folded-kernels}.

For the radial integral we use $N_{\mathcal{E}}$ energy nodes, with three
Gauss--Legendre nodes per panel and boundaries at
$\mathcal E/\EF=\pm10^{-3}2^j$ ($j=0,\ldots,9$) and $\pm1$.
At small $|\omega_n|$, the peak of the pair propagator can be narrower
than the panel containing $\mathcal E=0$. To resolve it, we integrate
the reference propagator $1/(A_n^2+\mathcal E^2)$ analytically against
the quadratic basis on each panel, with $A_n=\omega_n Z(\omega_n,0)$.
Let $\ell_i(\mathcal E)$ be the basis function at $\mathcal E_i$,
extended by zero outside its panel. With $Z_{ni}=Z(\omega_n,\mathcal E_i)$,
the combined frequency and radial weight is
\begin{align}
 p_{ni}=Tg_n\,\frac{A_n^2+\mathcal E_i^2}{(\omega_n Z_{ni})^2+\mathcal E_i^2}
 \int_{-\EF}^{\EF}\frac{\ell_i(\mathcal E)}{A_n^2+\mathcal E^2}\,d\mathcal E .
 \label{Eq:SM-radial-product-weights}
\end{align}
The integral requires three polynomial moments per panel. The ratio in
Eq.~\eqref{Eq:SM-radial-product-weights} restores $Z(\omega_n,\mathcal E_i)$
at each node, and the interaction retains both independent radii.
The weights are positive on the grids used here.

Writing $k_i=k(\mathcal E_i)$, the normal equation becomes
\begin{align}
 Z_{ni}=1+\frac{\rho_0}{\omega_n}\sum_{m,j}
 [\mathcal V^{(\text{ex})}_0]^-_{nm}(k_i,k_j)\,p_{mj}\,\omega_mZ_{mj}.
 \label{Eq:SM-full-radial-folded-Z}
\end{align}
We start from $Z=1$, update Eq.~\eqref{Eq:SM-radial-product-weights}
at each iteration, and mix $60\%$ of the new $Z$ with $40\%$ of the
previous value. The stopping criterion is a maximum unmixed residual
$|Z^{\rm new}_{ni}-Z_{ni}|/\max(1,|Z_{ni}|)<2\times10^{-9}$ over all
nodes, with at most 200 iterations. For pairing, the transformation
$\psi_{L,ni}=\sqrt{p_{ni}}\,\Phi_L(\omega_n,\mathcal E_i)$ gives
\begin{align}
 \eta_L\psi_{L,ni}=\sum_{m,j}M^{(L)}_{ni,mj}\psi_{L,mj},\qquad
 M^{(L)}_{ni,mj}=\rho_0\sqrt{p_{ni}}\,
 [\mathcal V_L^{(\mathrm{BCS})}]^+_{nm}(k_i,k_j)\sqrt{p_{mj}} .
 \label{Eq:SM-grouped-product-matrix}
\end{align}
Since the projected interaction is symmetric under interchange of its
radii and even in the transfer frequency, $M^{(L)}$ is real symmetric.
The physical gap is $\Delta_L(\omega_n,\mathcal E_i)=
\psi_{L,ni}/(Z_{ni}\sqrt{p_{ni}})$. For $N_\omega N_{\mathcal{E}}\leq1024$
we diagonalize directly. For larger matrices we use a restarted Lanczos
solver targeting the largest algebraic eigenvalue, with tolerance
$2\times10^{-8}$, 24 Lanczos vectors and at most 700 iterations.
For each normalized eigenvector the residual satisfies
$\|M^{(L)}\psi_L-\eta_L\psi_L\|_2\leq2\times10^{-7}\max(1,|\eta_L|)$.

For the static reference, Eq.~\eqref{Eq:EM-static-gap} gives a radial
matrix on the same nodes. The thermal weight replaces the Matsubara sum,
\begin{align}
 Q_j(T)=\int_{-\EF}^{\EF}\ell_j(\mathcal E)
 \frac{\tanh(\mathcal E/2T)}{2\mathcal E}\,d\mathcal E,\qquad
 M^{(L)}_{ij}=\rho_0\sqrt{Q_i(T)}\,\mathcal V_L^{(\mathrm{BCS})}(0;k_i,k_j)\sqrt{Q_j(T)} .
 \label{Eq:SM-full-radial-static-weights}
\end{align}
The largest eigenvalue determines the onset, with $Z=1$ and
$\psi_{L,i}=\sqrt{Q_i(T)}\,\Delta_L(\mathcal E_i)$.

\subsection{Interaction grids and phase boundaries}
\label{Sec:SM-full-radial-numerics}

Table~\ref{Tab:SM-full-radial-parameters} gives the parameters for
Fig.~\ref{Fig:phase-rs-D5-D10}. Figure~\ref{Fig:Tc-cutoff-competition}
uses the same grids at $r_s=16$, $D=5$, and $b=1$.

\begin{table}[htbp]
 \caption{Parameters for the circular-model phase diagram. The dynamical calculations use self-consistent $Z$, $\chi=0$, and zero-temperature screening. The static BCS calculation uses the same radial window and the full Matsubara sum.}
 \label{Tab:SM-full-radial-parameters}
 \centering
 \begin{ruledtabular}
 \begin{tabular}{p{0.27\linewidth}p{0.66\linewidth}}
 Ingredient & Setting\\
 \hline
 Interaction parameters & $r_s=8,16$ at each fixed $D=5,10$; $b\leq4$\\
 Pairing channels & All signed odd $L$ through $|L|=11$\\
 Physical windows & $\Lambda'=\EF$; dynamical $\Lambda/\EF=0.5,1,\ldots,5$,
 with no external frequency tail\\
 Radial quadrature & $N_{\mathcal{E}}=63$ nodes on 21 three-node Gauss panels\\
 Angular quadrature & 12-point Gauss--Legendre rule per panel;
 endpoint refinement and a split at $q=2k_F$\\
 Transfer-frequency table & Zero transfer and 655 positive frequencies from
 $10^{-11}\EF$ to $10\EF$; low-temperature extensions use 710 positive
 frequencies down to $9.79\times10^{-13}\EF$, with the same logarithmic
 spacing and upper limit\\
 Matsubara quadrature & $N_\omega^{\rm exact}=80$, $h_{\max}=0.032$\\
 Frequency-resolution checks & $N_\omega^{\rm exact}=160$, $h_{\max}=0.016$ at selected points\\
 Temperature thresholds & Dynamical display floor $T/\EF=10^{-12}$,
 checked by onset searches or fixed-temperature eigenvalues;
 baseline onset searches start with a $10^{-10}$ floor; static $10^{-14}$\\
 \end{tabular}
 \end{ruledtabular}
\end{table}

We evaluate the angular projections on 16 endpoint-refined panels
over $[0,\pi]$, splitting at $|\vex q|=2k_F$ when it lies inside a panel.
Quadratic changes of variable resolve the endpoints and the $2k_F$ cusp.
For each interaction we compute the instantaneous contribution separately
and tabulate the frequency-dependent part in units of $1/\rho_0$.
We keep its zero-transfer radial matrix exactly and compress its
difference from that matrix by singular-value decomposition, with
transfer frequency indexing rows and radial pairs indexing columns.
Off-diagonal radial entries carry a factor $\sqrt{2}$ in this
decomposition to account for both orderings. At each tabulated transfer
the maximum entrywise reconstruction error is below $10^{-10}$ times
the largest absolute table entry, with an absolute tolerance floor of
$10^{-12}$. We interpolate the frequency coefficients with cubic
splines and apply the separated radial and frequency matrices directly
in the Lanczos iterations. For $\min(\omega_n,\omega_m)<
10^{-5}\max(\omega_n,\omega_m)$ we evaluate the normal difference in
Eq.~\eqref{Eq:SM-full-radial-folded-kernels} by multiplying the spline
derivative at the larger frequency by $-2\min(\omega_n,\omega_m)$.

We refine the $b$ grid between different leading channels until the
bracket width is at most $0.125$ and plot the boundary at its midpoint.
In panel (d) at $\Lambda/\EF=5$, $b=2.125$ is the midpoint between
$L=+1$ at $b=2.0625$ and $L=+3$ at $b=2.1875$. The ranking at the
midpoint is unresolved. At $r_s=8$, $D=10$, $\Lambda/\EF=0.5$, the
plotted phase between $b=3.375$ and $3.75$ joins like-symmetry
endpoints verified to $10^{-12}\EF$. Interior samples were tested
only to $10^{-10}\EF$. Small-$b$ dynamical extensions stop at
$b=0.125$ when $L=-1$ persists to that sample.

Dynamical gray regions interpolate samples with all twelve eigenvalues
below unity at $T=10^{-12}\EF$. For the eleven remaining floor checks,
seven samples met this condition and four had only $\eta_{-1}>1$.
We assigned the latter to $L=-1$ without determining a new $T_c$.
Gray--colored boundaries lie at the midpoints of brackets of width at
most $0.125$. For the static strips, intervals touching a sample below
$10^{-14}\EF$ are gray, including boundary brackets of width at most
$0.1$. The range $0\leq b<0.1$ is blank.

On the refined frequency grid we repeated four checks near the search floor,
the two with $0.9<\max_L\eta_L<1$ and the two above threshold with a
subleading eigenvalue above $0.9$. All four retained their channel
ordering and threshold classification. The eigenvalue shifts were below
$5.7\times10^{-5}$. For example, at $(r_s,D,b,\Lambda/\EF)=(8,10,0.1,1)$
the subleading $\eta_{+3}=0.994093$ shifted by $3.0\times10^{-5}$.
At $(16,5,3.5,3.5)$ the refined grid also retained $\eta_{+3}>1$
and $\eta_{+5}<1$ near the onset.

\section{Radial and Matsubara-grid convergence}
\label{Sec:SM-grid-convergence}

We test the grid at two points in the phase diagram. Case A
$(r_s,D,b,\Lambda/\EF)=(16,5,1,5)$ has a leading $L=+1$ onset.
In case B, $(16,10,3.875,4)$, the $L=+3$ and $+5$ onsets are close.
For each case we vary the radial and frequency grids independently
(Table~\ref{Tab:SM-grid-convergence-settings}), recompute $Z$, and
compare all twelve pairing channels. The screening, angular
quadrature, and transfer-frequency interpolation are fixed. Case A
uses the extended 710-point positive transfer grid and case B uses
the 655-point grid of Table~\ref{Tab:SM-full-radial-parameters}.

\begin{table}[htbp]
 \caption{Radial and frequency grids used in the convergence tests. We vary the two grids independently. The phase diagram uses $N_{\mathcal{E}}=63$ and the medium frequency grid.}
 \label{Tab:SM-grid-convergence-settings}
 \centering
 \begin{ruledtabular}
 \begin{tabular}{lccc}
 Resolution & $N_{\mathcal{E}}$ & $N_\omega^{\rm exact}$ & $h_{\max}$\\
 \hline
 Small  & 45  & 40  & 0.064\\
 Medium & 63  & 80  & 0.032\\
 Large  & 129 & 160 & 0.016\\
 \end{tabular}
 \end{ruledtabular}
\end{table}

\begin{figure}[htbp]
 \centering
 \includegraphics[width=0.85\textwidth]{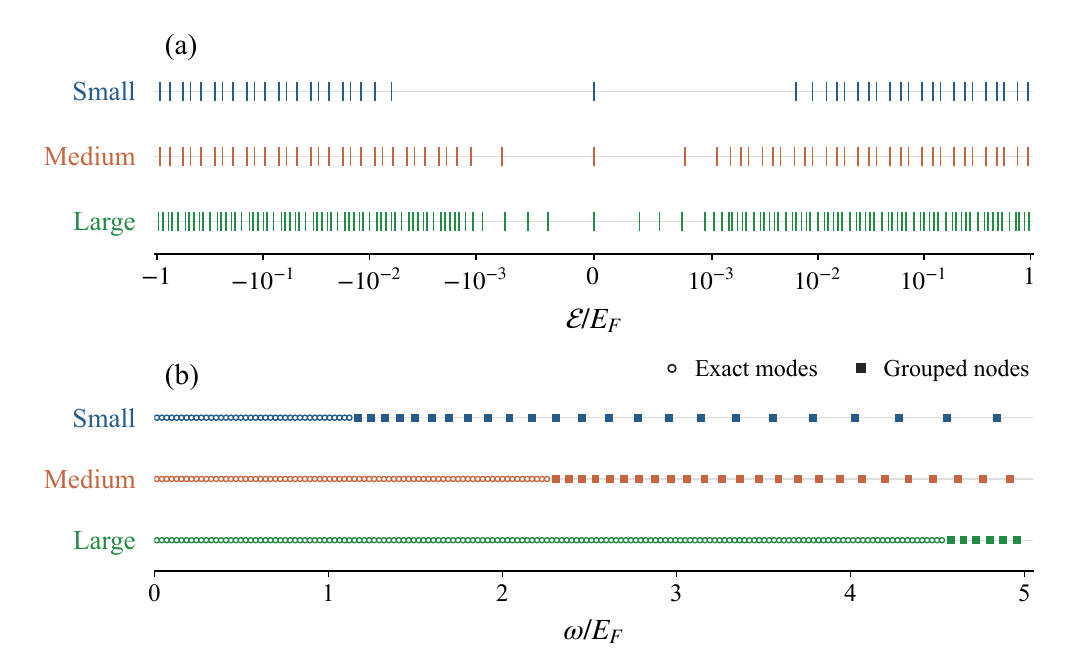}
 \caption{Radial and positive fermionic-frequency grids. (a) Radial meshes with $N_{\mathcal{E}}=45,63,129$ on a symmetric logarithmic axis, linear for $|\mathcal E|\leq10^{-3}\EF$. (b) Frequency grids at $T/\EF\simeq4.51672\times10^{-3}$ in case A. Open circles denote exact Matsubara nodes and filled squares denote logarithmic quadrature nodes. The three grids have $N_\omega=64,105,166$, respectively. The full sum has $N_\omega=176$.}
 \label{Fig:SM-grid-sampling}
\end{figure}

Figure~\ref{Fig:SM-grid-sampling} shows the grids. To obtain 45
radial nodes we remove the boundaries at $\mathcal E/\EF=\pm0.001$,
$\pm0.002$, and $\pm0.004$ from the 63-node mesh. To obtain 129 nodes
we bisect each noncentral panel of the 63-node mesh and split its
central panel at $\pm0.0005\EF$. All three include the Fermi surface.

We bracket the onset by $\eta_L(T_{\rm low})\geq1>\eta_L(T_{\rm high})$
and report $\sqrt{T_{\rm low}T_{\rm high}}$ as the midpoint.
We refine the brackets until $T_{\rm high}/T_{\rm low}-1\leq0.5\%$.
If competing brackets still overlap we refine toward $0.05\%$.
In each case, all nine grids give the same temperature bracket for the
leading channel ($L=+1$ in case A and $L=+3$ in case B)
(Table~\ref{Tab:SM-grid-convergence-onsets}). Increasing the radial
resolution from 63 to 129 nodes raises the $L=+5$ midpoint by $0.80\%$,
with its bracket still below the $L=+3$ bracket.

\begin{table}[htbp]
 \caption{Search intervals for $10^3T_c/\EF$ on all nine combinations of radial and frequency grids. S, M, and L identify the frequency grids in Table~\ref{Tab:SM-grid-convergence-settings}.}
 \label{Tab:SM-grid-convergence-onsets}
 \centering
 \begin{ruledtabular}
 \begin{tabular}{cc|c|cc}
 $N_{\mathcal{E}}$ & Frequency grid & Case A: $L=+1$
 & Case B: $L=+3$ & Case B: $L=+5$\\
 \hline
 45  & S & $[4.5600,4.5745]$ & $[3.5843,3.5936]$ & $[3.5373,3.5467]$\\
 45  & M & $[4.5600,4.5745]$ & $[3.5843,3.5936]$ & $[3.5373,3.5467]$\\
 45  & L & $[4.5600,4.5745]$ & $[3.5843,3.5936]$ & $[3.5373,3.5467]$\\
 63  & S & $[4.5600,4.5745]$ & $[3.5843,3.5936]$ & $[3.5373,3.5467]$\\
 63  & M & $[4.5600,4.5745]$ & $[3.5843,3.5936]$ & $[3.5373,3.5467]$\\
 63  & L & $[4.5600,4.5745]$ & $[3.5843,3.5936]$ & $[3.5373,3.5467]$\\
 129 & S & $[4.5600,4.5745]$ & $[3.5843,3.5936]$ & $[3.5656,3.5750]$\\
 129 & M & $[4.5600,4.5745]$ & $[3.5843,3.5936]$ & $[3.5656,3.5750]$\\
 129 & L & $[4.5600,4.5745]$ & $[3.5843,3.5936]$ & $[3.5656,3.5750]$\\
 \end{tabular}
 \end{ruledtabular}
\end{table}

\begin{figure}[htbp]
 \centering
 \includegraphics[width=0.8\textwidth]{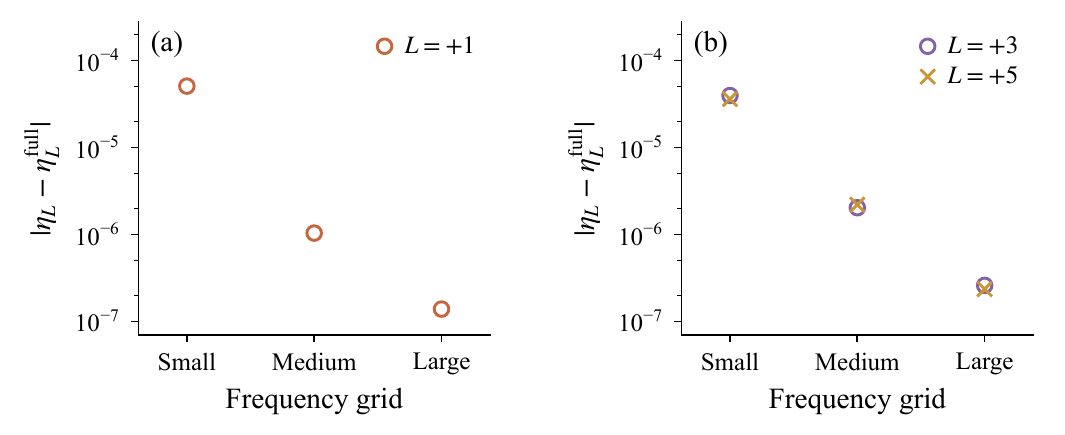}
 \caption{Absolute difference in the pairing eigenvalue between grouped quadrature and the full Matsubara sum at (a) the case-A and (b) the case-B temperature in Table~\ref{Tab:SM-full-matsubara-eigenvalues}. Both calculations use $N_{\mathcal{E}}=63$ and self-consistent $Z$ on the indicated frequency grid.}
 \label{Fig:SM-full-matsubara-comparison}
\end{figure}

For a direct comparison with the full Matsubara sum, we fix
$N_{\mathcal{E}}=63$ and use $T/\EF\simeq4.51672\times10^{-3}$ in case A and
$3.57505\times10^{-3}$ in case B. The full sums contain 176 and 178
positive fermionic frequencies, respectively. Table~\ref{Tab:SM-full-matsubara-eigenvalues}
gives the eigenvalues and Fig.~\ref{Fig:SM-full-matsubara-comparison}
plots their deviations from the full-grid results. The largest absolute
deviation among the three eigenvalues is below $2.3\times10^{-6}$
on the medium grid and $3\times10^{-7}$ on the large grid. In case B,
the full-grid splitting is $\eta_{+3}-\eta_{+5}\simeq1.46\times10^{-3}$.

\begin{table}[htbp]
 \caption{Pairing eigenvalues at the fixed temperatures given in the text, using $N_{\mathcal{E}}=63$. $N_\omega$ counts the positive-frequency nodes in each calculation.}
 \label{Tab:SM-full-matsubara-eigenvalues}
 \centering
 \begin{ruledtabular}
 \begin{tabular}{l|rr|rrr}
 & \multicolumn{2}{c|}{Case A} & \multicolumn{3}{c}{Case B}\\
 Frequency grid & $N_\omega$ & $\eta_{+1}$
 & $N_\omega$ & $\eta_{+3}$ & $\eta_{+5}$\\
 \hline
 Small  & 64  & 1.000597506 & 64  & 1.000213560 & 0.998759073\\
 Medium & 105 & 1.000647375 & 105 & 1.000255289 & 0.998797408\\
 Large  & 166 & 1.000648552 & 167 & 1.000253515 & 0.998795441\\
 Full   & 176 & 1.000648414 & 178 & 1.000253254 & 0.998795205\\
 \end{tabular}
 \end{ruledtabular}
\end{table}

\begin{figure}[htbp]
 \centering
 \includegraphics[width=0.8\textwidth]{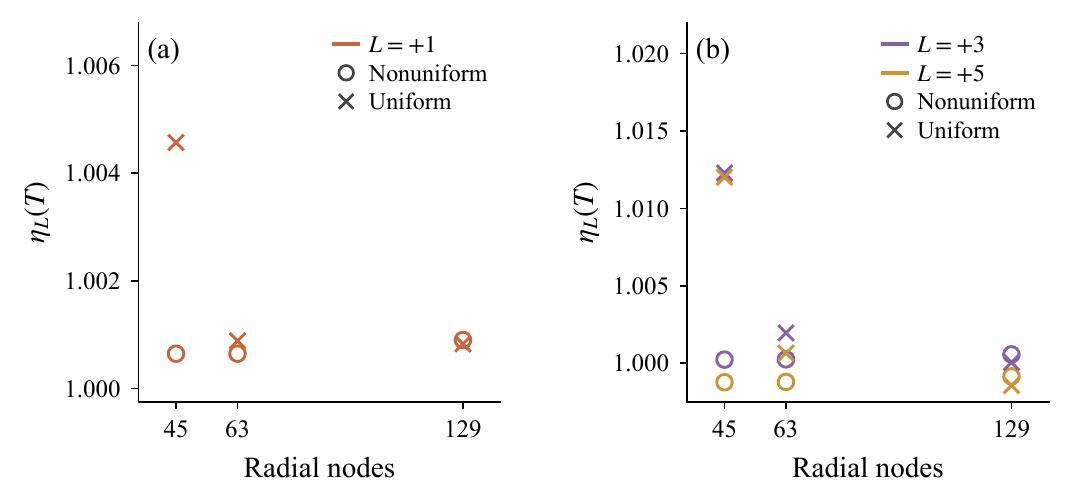}
 \caption{Pairing eigenvalues versus the number of radial nodes $N_{\mathcal{E}}$ at the fixed temperatures of (a) case A and (b) case B. Open circles denote nonuniform nodes with product integration, and crosses denote uniform nodes with trapezoidal weights. Each calculation uses the full Matsubara sum and recomputes $Z$ on its radial grid.}
 \label{Fig:SM-radial-grid-comparison}
\end{figure}

Keeping every Matsubara frequency, we also compare the nonuniform radial
grid with an equally spaced grid using trapezoidal weights and including
$\mathcal E=0,\pm\EF$ (Fig.~\ref{Fig:SM-radial-grid-comparison}).
All displayed grids retain $\eta_{+3}>\eta_{+5}$ in case B.
A 257-node uniform grid agrees with the 129-node nonuniform grid to
within $6\times10^{-5}$ in case A and $1.4\times10^{-5}$ for both
channels in case B.

For static screening we compare 63 and 261 radial nodes at all 44
positive-$b$ samples, adding an intermediate 129-node grid at ten
samples. At every resolution 36 samples give a leading $L=-1$ onset
and eight fall below the $10^{-14}\EF$ search floor. The largest
relative change in the $T_c$ midpoint is $0.451\%$, comparable to the
$0.5\%$ search resolution. Increasing the angular quadrature from
12 to 24 points per panel also preserves the leading channel at
$(r_s,D,b)=(8,10,4)$ and $(16,10,0.2)$.

\section{Dynamical pairing in rhombohedral tetralayer graphene}
\label{Sec:SM-tetralayer}

\subsection{Band dispersion and screening}

We consider the spin- and valley-polarized first conduction band of ABCA
tetralayer graphene. We use the eight-orbital Hamiltonian of
Ref.~\cite{ChouYZ2025} in the basis $(A_1,B_1,\ldots,A_4,B_4)$, with
$\vex{k}$ measured from $+\vex{K}$. The diagonal and upper off-diagonal blocks in the layer basis are
\begin{align}
 h_{jj} &= \begin{pmatrix}
 U_j+\delta\delta_{j1}&v_0(k_x-ik_y)\\
 v_0(k_x+ik_y)&U_j+\delta\delta_{j4}
 \end{pmatrix},\qquad
 h_{j,j+1} = \begin{pmatrix}
 v_4(k_x-ik_y)&v_3(k_x+ik_y)\\ \gamma_1&v_4(k_x-ik_y)
 \end{pmatrix},\qquad
 h_{j,j+2} = \begin{pmatrix}0&\gamma_2/2\\0&0\end{pmatrix},
 \label{Eq:SM-tetra-band}
\end{align}
with the lower blocks fixed by Hermiticity. Here $U_j=(2j-5)\Delta_1/3$ and
$v_i=\sqrt{3}a_0\gamma_i/2$ for $i=0,3,4$, with lattice constant
$a_0=0.246$ nm. We use $\Delta_1=67$ meV and
$(\gamma_0,\gamma_1,\gamma_2,\gamma_3,\gamma_4,\delta)
=(3100,380,-15,-290,-141,-10.5)$ meV. We take the fifth eigenvalue
$E_{\vex{k}}$ in ascending order and choose the $B_4$ component of its
normalized spinor $|u_{\vex{k}}\rangle$ real and positive.

\begin{figure}[htbp]
 \centering
 \includegraphics[width=0.38\textwidth]{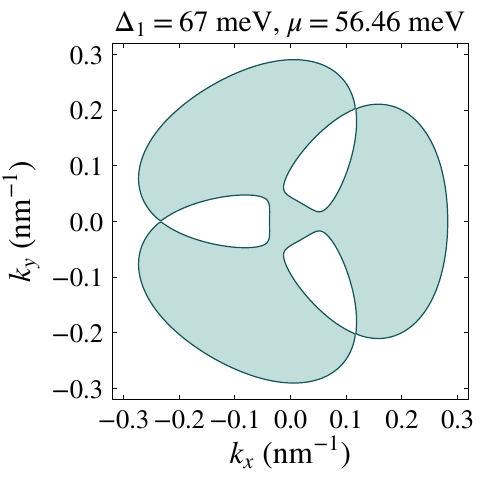}
 \caption{Fermi contour of the first ABCA conduction band at
 $\Delta_1=67$ meV and $\mu=56.46$ meV. Momenta are measured from
 $+\vex K$. The shaded area contains the occupied states and gives
 $n_e=5.24\times10^{11}\,\mathrm{cm}^{-2}$ at $T=0$.}
 \label{Fig:SM-tetra-contour}
\end{figure}

We fix $\mu=56.46$ meV. The carrier Fermi energy is
$\EF=\mu-\min_{\vex{k}}E_{\vex{k}}=1.188$ meV, and the area enclosed
by the occupied region in Fig.~\ref{Fig:SM-tetra-contour} gives
$n_e=5.24\times10^{11}\,\mathrm{cm}^{-2}$. At $\epsilon=5$ and
$e^2=1440$ meV\,nm, the characteristic Coulomb energy is
$E_C=(e^2/\epsilon)\sqrt{\pi n_e}\simeq37$ meV, or $31\EF$
[Eq.~\eqref{Eq:EM-tetra-energy}]. We use $\Lambda=16\EF$ and $31\EF$
and compare $d_M=10$, 30, and 50 nm at the same chemical potential.
The 10 nm case uses the gate distance of Ref.~\cite{ChouYZ2025}.

Projection of the density onto the active band gives the Bloch overlap
$\langle u_{\vex{k}}|u_{\vex{k}'}\rangle$ for scattering from
$\vex{k}'$ to $\vex{k}$. The two density vertices of the particle-hole
bubble give its squared modulus. With $\tilde E_{\vex{k}}=E_{\vex{k}}-\mu$,
the single-flavor intraband polarization and the RPA interaction are
\begin{align}
 \Pi_{\mathrm{tet}}(\nu_n,\vex{q};T)
 &=-\int\frac{d^2\vex{k}}{(2\pi)^2}
   \big|\langle u_{\vex{k}}|u_{\vex{k}+\vex{q}}\rangle\big|^2
   \frac{n_F(\tilde E_{\vex{k}})-n_F(\tilde E_{\vex{k}+\vex{q}})}
        {i\nu_n+\tilde E_{\vex{k}}-\tilde E_{\vex{k}+\vex{q}}},
 \label{Eq:SM-tetra-bubble}\\
 W_{\mathrm{tet}}(\nu_n,\vex{q};T)
 &=\frac{V_{\vex{q}}}{1+V_{\vex{q}}\Pi_{\mathrm{tet}}(\nu_n,\vex{q};T)} .
 \label{Eq:SM-tetra-screening}
\end{align}
Here $n_F(E)=(e^{E/(k_BT)}+1)^{-1}$ and $V_{\vex{q}}$ is the gated
Coulomb interaction. We evaluate the polarization at each temperature
using the reference dispersion and fixed $\mu$. Within one valley
$E_{-\vex{k}}$ can differ from $E_{\vex{k}}$, so the screened interaction can
be complex at finite frequency.

\subsection{Normal renormalization and linearized gap equation}

We apply the saddle-point equations
\eqref{Eq:SM-HS-normal-saddle} and \eqref{Eq:SM-HS-pair-saddle} to the
projected band. In both equations the transferred frequency and momentum
are $\nu_{n-m}=\omega_n-\omega_m$ and $\vex{q}=\vex{k}-\vex{k}'$.
Here $\omega_m=(2m+1)\pi k_BT$, and the signed Matsubara sum includes
all $|\omega_m|\leq\Lambda$. We integrate over the domain $\mathcal D$
where at least one partner lies within $40$ meV of $\mu$,
$\min(|\tilde E_{\vex{k}'}|,|\tilde E_{-\vex{k}'}|)\leq40$ meV.

In the normal saddle the exchange of $\vex{k}$ and $\vex{k}'$ produces
$\langle u_{\vex{k}}|u_{\vex{k}'}\rangle
 \langle u_{\vex{k}'}|u_{\vex{k}}\rangle
 =|\langle u_{\vex{k}}|u_{\vex{k}'}\rangle|^2$.
The bare exchange is frequency independent. Subtracting it leaves the
normal self-energy that contributes to $Z$,
\begin{align}
 \Sigma^{c}(\omega_n,\vex{k})
 &=-k_BT\sum_{|\omega_m|\leq\Lambda}
 \int_{\mathcal D}\frac{d^2\vex{k}'}{(2\pi)^2}\,
 [W_{\mathrm{tet}}(\nu_{n-m},\vex{q};T)-V_{\vex{q}}]\,
 \big|\langle u_{\vex{k}}|u_{\vex{k}'}\rangle\big|^2 G(\omega_m,\vex{k}').
 \label{Eq:SM-tetra-Sigma}
\end{align}
Taking the frequency-odd part and using
$\Sigma^{c}(-\omega_n,\vex{k})=\Sigma^{c}(\omega_n,\vex{k})^*$
gives
\begin{align}
 Z(\omega_n,\vex{k})
 &=1-\frac{\Sigma^{c}(\omega_n,\vex{k})-\Sigma^{c}(-\omega_n,\vex{k})}{2i\omega_n}
 =1-\frac{\operatorname{Im}\Sigma^{c}(\omega_n,\vex{k})}{\omega_n}.
 \label{Eq:SM-tetra-Z}
\end{align}
With $\chi=0$ we insert
$G(\omega_m,\vex{k}')=[i\omega_m Z(\omega_m,\vex{k}')-\tilde E_{\vex{k}'}]^{-1}$
into Eq.~\eqref{Eq:SM-tetra-Sigma}. This gives Eq.~\eqref{Eq:EM-tetra-Z},
with the imaginary part acting on the product $(W_{\mathrm{tet}}-V_{\vex{q}})G$.
We solve for $Z$ at fixed $W_{\mathrm{tet}}$ before computing either pairing sector.

For an intravalley Cooper pair of total momentum $2\vex{K}$ the two partners scatter from
$\vex{K}\pm\vex{k}'$ to $\vex{K}\pm\vex{k}$. Their density vertices
give $\langle u_{\vex{k}}|u_{\vex{k}'}\rangle
      \langle u_{-\vex{k}}|u_{-\vex{k}'}\rangle$.
Keeping the term linear in the anomalous self-energy and inserting it
into the pair saddle gives
\begin{align}
 \mathcal G_{12}(\omega_m,\vex{k}')
 &=G(\omega_m,\vex{k}')G(-\omega_m,-\vex{k}')\Phi_L(\omega_m,\vex{k}'),
 \label{Eq:SM-tetra-anomalous}\\
 \eta_L(T)\Phi_L(\omega_n,\vex{k})
 &=-k_BT\sum_{|\omega_m|\leq\Lambda}\int_{\mathcal D}\frac{d^2\vex{k}'}{(2\pi)^2}\,
 W_{\mathrm{tet}}(\nu_{n-m},\vex{q};T)
 \langle u_{\vex{k}}|u_{\vex{k}'}\rangle\langle u_{-\vex{k}}|u_{-\vex{k}'}\rangle\,
 \mathcal G_{12}(\omega_m,\vex{k}').
 \label{Eq:SM-tetra-gap}
\end{align}
Together these give Eq.~\eqref{Eq:EM-tetra-gap}. The two propagators retain the dispersions and $Z$
factors at their respective momenta. Rescaling the two Nambu fields gives
the physical gap
$\Delta_L(\omega_n,\vex{k})=\Phi_L(\omega_n,\vex{k})/
\sqrt{Z(\omega_n,\vex{k})Z(\omega_n,-\vex{k})}$.

We compare the $C_3$ sectors containing $p_-$ and $p_+$. For a
counterclockwise rotation $R$ by $2\pi/3$, their angular dependence
and the Pauli condition read
\begin{align}
 \Phi_L(\omega_n,R\vex{k})&=e^{2\pi iL/3}\Phi_L(\omega_n,\vex{k}),
 \qquad
 \Phi_L(-\omega_n,-\vex{k})=-\Phi_L(\omega_n,\vex{k}),\qquad L=\pm1.
 \label{Eq:SM-tetra-symmetries}
\end{align}
Each sector can mix harmonics differing by three. The Pauli condition
determines $\Phi_L$ at negative frequencies from the positive-frequency solution.

\subsection{Static reference, onsets, and numerical details}

For static screening we use $W_{\mathrm{tet}}(0,\vex{q};T)$ and $Z=1$.
The gap is then frequency independent. Summing the two bare partner
propagators over all fermionic Matsubara frequencies by partial fractions gives
\begin{align}
 C_T(\vex{k})
 &= k_BT\sum_m\frac{1}{(i\omega_m-\tilde E_{\vex{k}})(-i\omega_m-\tilde E_{-\vex{k}})}
 =\frac{\tanh[\tilde E_{\vex{k}}/(2k_BT)]+\tanh[\tilde E_{-\vex{k}}/(2k_BT)]}
        {2(\tilde E_{\vex{k}}+\tilde E_{-\vex{k}})} .
 \label{Eq:SM-tetra-bcs-weight}
\end{align}
We take the continuous limit when the denominator vanishes. In the static
gap equation, $k_BT\sum_m\mathcal G_{12}(\omega_m,\vex{k}')$ therefore
reduces to $C_T(\vex{k}')\Phi_L(\vex{k}')$. We also use this weight to report
the normal-state average in Table~\ref{Tab:SM-tetra-onsets},
\begin{align}
 \overline Z_0(T) &=
 \frac{\int_{\mathcal D}d^2\vex{k}\,C_T(\vex{k})Z(\pi k_BT,\vex{k})}
      {\int_{\mathcal D}d^2\vex{k}\,C_T(\vex{k})}.
 \label{Eq:SM-tetra-Z-average}
\end{align}

\begin{table}[htbp]
 \caption{Gate-distance dependence of pairing in ABCA tetralayer graphene.
 Each heading identifies the leading sector. The eigenvalue shown is
 that of the competing sector, evaluated at $T_c$ for static BCS
 ($\overline Z_0=1$) and at the lower end of the $T_c$ bracket for
 dynamical screening. The dynamical $\overline Z_0$ is evaluated
 at the same temperature.}
 \label{Tab:SM-tetra-onsets}
 \centering
 \begin{tabular}{c|cc|ccc|ccc}
 \hline\hline
 & \multicolumn{2}{c|}{Static BCS ($p_-$)}
 & \multicolumn{3}{c|}{Dynamical, $\Lambda=16\EF$ ($p_+$)}
 & \multicolumn{3}{c}{Dynamical, $\Lambda=31\EF$ ($p_+$)}\\
 $d_M$ (nm) & $T_c$ (K) & $\eta_{+1}$
 & $T_c$ (K) & $\eta_{-1}$ & $\overline Z_0$
 & $T_c$ (K) & $\eta_{-1}$ & $\overline Z_0$\\
 \hline
 10 & 2.82 & 0.245 & 0.161 & 0.732 & 4.14 & 0.517 & 0.712 & 3.76\\
 30 & 2.82 & 0.245 & 0.46  & 0.793 & 3.93 & 1.07  & 0.789 & 3.62\\
 50 & 2.82 & 0.245 & 0.55  & 0.805 & 3.91 & 1.19  & 0.808 & 3.62\\
 \hline\hline
 \end{tabular}
\end{table}

The dominant harmonic of $\Delta_L(\pi k_BT,\vex{k})$ identifies the
chirality. Static screening favors $p_-$ and dynamical screening favors
$p_+$ at both cutoffs for all three gate distances. At $d_M=10$ nm the
dynamical eigenvalue drops below unity on warming at a Matsubara cutoff
step. At 30 and 50 nm we quote the midpoint of the $T_c$ bracket.
Its full width is below 10\% of the midpoint in each case, and the
eigenvalue remains below unity at the warm edge of the next Matsubara interval.

We evaluate the polarization on an $801^2$ square momentum grid
(spacing $0.003$ nm$^{-1}$) and store it on a $201^2$ transfer grid
(spacing $0.012$ nm$^{-1}$, components from $-1.2$ to $1.2$ nm$^{-1}$).
We average over $C_3$ rotations and interpolate bilinearly in momentum.
For $W_{\mathrm{tet}}$ we interpolate linearly in $|\nu_n|$ between
the static value, 71 logarithmic nodes from $10^{-3}$ to $10^3$ meV,
and eight additional nodes through $10^4$ meV. The transition-energy
quadrature uses 2049 logarithmic nodes from $10^{-8}$ to $10^5$ meV.
We interpolate the band on 3501 radii up to $1.75$ nm$^{-1}$.

For the pairing calculation we use 24 angular rays for static BCS
and 48 for dynamical screening (1712 and 3728 momenta per
$2\pi/3$ wedge, respectively). We use two-point Gauss--Legendre
quadrature on each radial segment, with boundaries at turning points,
Fermi crossings and $|\tilde E_{\pm\vex{k}}|=0.002(1.6)^j$ meV
($j=0,1,\ldots$) up to 40 meV. All $|\omega_m|\leq\Lambda$ enter with
unit multiplicity. The undamped $Z$ residual is below $2\times10^{-5}$
in absolute value and $2\times10^{-6}$ relative to $\max(1,|Z|)$.
We compute four dynamical eigenpairs per sector with a 24-vector
Krylov subspace and tolerance $3\times10^{-6}$.

\end{document}